\documentclass{article} \usepackage{csquotes} \usepackage[centertags]{amsmath} \usepackage{amssymb} \usepackage{amsthm} \usepackage{amsfonts} \usepackage[margin=3.5cm]{geometry}\usepackage{graphicx} \usepackage{subcaption} \usepackage{authblk} \usepackage{color} \usepackage{algorithm} \usepackage{algpseudocode}  \newtheorem{theorem}{Theorem}   \theoremstyle{definition}  \theoremstyle{remark} \newtheorem{remark}{Remark} \usepackage{setspace} \usepackage{natbib}
\usepackage{float}\usepackage{textcase}

\usepackage{url}

\begin{document}
\onehalfspacing
\title{A Threshold-Triggered Stochastic Model for the Evaluation of Control Policies}
\author[1]{Vasileios E. Papageorgiou}
\author[2]{Antonis Economou}
\affil[1,2]{Department of Mathematics, National and Kapodistrian University of Athens, Athens, Greece. 

Email: vpapageor@math.uoa.gr$^1$, aeconom@math.uoa.gr$^2$

}
\date{} \maketitle

\begin{abstract} 
\noindent
 We develop a stochastic susceptible--infectious--removed model for exploring threshold-triggered policies by modeling the epidemic as a continuous-time Markov chain with hysteretic threshold control. Interventions are initiated when the infectious count exceeds an upper activation level $u_A$ and are withdrawn once it falls to a lower de-activation level $l_A$. The binary control state yields a sparse infinitesimal generator with a block structure. Using this structure, we derive numerically stable, element-wise formulas for the Laplace--Stieltjes transforms and moments of the extinction time, as well as the generating functions and point-mass distributions of the total number of infections. These recursions do not require the construction of the full generator, which reduces the memory and computational requirements of the analysis. An application to the 2024--2025 measles outbreak in Ireland, with parameters estimated from weekly notification data, illustrates how threshold placement affects expected outbreak size and epidemic duration: earlier activation and stricter measures reduce the expected number of infections but prolong the epidemic. 
\\

\\


\end{abstract}

\section{Introduction}
Epidemic modeling, using mathematical representations of infectious-disease transmission, plays a central role in public health. A range of methods delivers reliable estimates of how contagion propagates through a population. Accurate characterization of these dynamics not only provides projections of outbreak trajectories but also supports the timely implementation of interventions, such as lockdowns and quarantine policies to mitigate health, social, and economic impacts.

Standard epidemic models build on the susceptible--infectious--susceptible (SIS) and susceptible--infectious--removed (SIR) frameworks \citetext{\citealp[pp.~63--116]{Brauer2019}; \citealp{Mirsaeedi2026}} and their extensions with further compartments, such as exposed, quarantined or vaccinated individuals \citep{Erdem2017,Ghostine2021,He2020}. These models are mostly deterministic and therefore do not capture the inherent variability of epidemic processes \citep{Keeling2008}. Stochastic alternatives, which combine compartmental models with Kalman filters or sequential Monte Carlo methods \citep{Endo2019,Papageorgiou2023c,Zhu2021b}, improve the fit and the forecasts of outbreak trajectories, but they focus on mean estimates and collective dynamics rather than on stochastic descriptors of the outbreak.

Stochastic epidemic models are particularly valuable for small populations or contexts where outcomes are highly sensitive to demographic, environmental, or transmission variability \citep{Allen2017,Britton2010}. Many works analyze standard epidemic  models as continuous-time Markov chains (CTMCs). For instance, \citet{Economou2015} study the maximum number of infections in a heterogeneous-contact SIS model, while \citet{Artalejo2010b} examine the same descriptor in the standard SIS setting. Furthermore, \citet{Almaraz2019} investigate the behavior of extreme scenarios in a two-strain SIS model.
Additional results include the derivation of algorithms for the number of susceptible individuals up to a wake-up time and for the revaccination time in a stochastic SIV framework \citep{Gamboa2022}. Emphasis is also placed on estimating the number of infections on $[0,T_w]$, alongside the wake-up time $T_w$ \citep{Gamboa2020a}.  \citet{Papageorgiou2023a} and \citet{Papageorgiou2024d} derive matrix-type formulas for the estimation of stochastic descriptors, such as the infection time of a susceptible individual and the remaining lifetime of an infectious individual, along with estimates for the maximum number of hospitalizations, based on Markovian SIRD and SIHRD models. \citet{Almaraz2016} study the time to reach a critical infection level in an SIS model with immigration, while \citet{Artalejo2012} propose algorithms for infection and recovery times in the SIR setting. Finally, discrete-time extensions of the aforementioned CTMC epidemic models are given by \citet{Gamboa2018}, \citet{Gmez-Corral2021} and \citet{Papageorgiou2025e}. 

Hysteretic and threshold-based behavioral responses have been represented via switching mechanisms and Preisach-type operators, highlighting strong path dependence and heterogeneity that can yield multiple endemic equilibria \citep{Rachinskii2022}, while heterogeneous vaccination responses have been modeled through a Preisach operator, together with an analysis of the global dynamics \citep{Kopfov2021}. In parallel, the operations research literature has proposed coupling SIR-type simulations of non-pharmaceutical interventions with optimization \citep{Duque2020,Yang2021}.

Existing studies underscore the relevance of threshold-based and capacity-constrained intervention rules, yet their conclusions are typically supported by extensive sensitivity analyses over theoretically selected parameter configurations. In addition, their evaluation of alternative intervention strategies is predominantly simulation-based. Although such approaches offer useful qualitative insights, they do not generally provide a unified stochastic threshold-triggered formulation in which the control mode is incorporated as an endogenous component of the epidemic process. Consequently, they are less suited to quantifying intervention performance at the distributional level, particularly with respect to tail risk and other uncertainty-sensitive performance measures.

To address this gap, we propose a stochastic extension of the classical SIR model that explicitly embeds intervention policies within a decision-analytic framework. In the proposed model, interventions are initiated when the number of infectious individuals exceeds an activation threshold $u_A$, and they are lifted only when the infectious population falls to a de-activation threshold $l_A$. This construction is inspired by hysteretic control mechanisms used in congestion and queueing systems, where the service rate is increased once the system exceeds a prescribed threshold and restored to its original level only after sufficient decongestion has occurred \citep{Economou2005}. Transferred to the epidemic context, this two-threshold policy yields a natural representation of intervention activation and relaxation.
The hysteretic two-threshold structure limits undesirable rapid switching between intervention states and provides a flexible mechanism for controlling both the timing and persistence of mitigation measures.

The proposed stochastic epidemic model is formulated as a three-dimensional CTMC. Incorporating control policies augments the standard state space with a binary control mode and induces a sparse generator with an exploitable block structure. In particular, the resulting Markov chain admits a block-triangular generator matrix whose blocks are themselves lower- or upper-triangular. Exploiting this structure and standard linear-algebraic results, we derive numerically stable, computationally efficient algorithms for key performance measures, including the Laplace--Stieltjes transforms (LSTs) and moments of the extinction time, as well as the generating functions and point-mass distributions of the total number of infections.

It is important to note that a common approach is to derive matrix-based expressions to estimate stochastic descriptors for epidemic systems with loops and bifurcations \citep{Amador2014,Amador2020,Fernndez-Peralta2021,Gamboa2024,Gmez-Corral2023,Papageorgiou2025c}. By contrast, we exploit the unidirectional SIR structure to obtain element-wise recursive formulas that substantially reduce the computational and memory requirements inherent in matrix-based representations.

 The methodology is illustrated with the 2024--2025 measles outbreak in Ireland, for which we compare control policies that differ in their activation and de-activation thresholds and in their stringency, in terms of the time to extinction and the total number of infections.

The rest of the paper is organized as follows. Section 2 introduces the stochastic SIR model with critical-threshold control policies and derives recursive, element-wise formulas for computing key quantities related to the extinction time and the total number of infections. Section 3 presents an application of the introduced method to data from the measles outbreak in Ireland during 2024–2025, examining how policy stringency and timing affect the course of the epidemic. Section 4 discusses the methodological innovations and summarizes the main findings. Finally, the paper concludes with two appendices that contain the technical details of the derivations.

\section{Methodology}

 In this section, we introduce a stochastic SIR model with threshold-triggered control policies and derive element-wise formulas for the time to extinction and the total number of infections.

\subsection{The threshold-triggered stochastic SIR model}

We consider a closed population of $N$ individuals, each of whom is, at any time, susceptible, infectious or removed. Each infectious individual makes contacts with each susceptible individual at the epochs of a Poisson process with rate $\beta^{(0)}$, which becomes $\beta^{(1)}\le\beta^{(0)}$ while control measures are in force, and every such contact infects the susceptible individual. Infectious periods are exponentially distributed with mean $1/\gamma$, after which individuals are removed. The Poisson processes and exponential random variables used to construct the model are mutually independent. 

In the examined framework, the progression of the disease enables intervention by public health authorities through the implementation of control measures. Specifically, when the number of infectious cases exceeds a certain upper threshold ($u_A$), a reduction in contact rates is enforced by health authorities, leading to a reduced transmission rate. The removal of these control measures occurs when the number of infectious cases falls to a predefined lower threshold ($l_A$). We assume that $l_A$ and $u_A$ are integers with $1\le l_A\le u_A<N$. This formulation induces two levels recording the frequency of contacts within the population, which serve as indicators of whether the control measures are in effect. In the present analysis, levels 0 and 1 correspond to the absence and enforcement of control measures, respectively.

We introduce a threshold-triggered stochastic SIR model, which is based on a three-dimensional CTMC, namely $\mathcal{X}=\{X(t) = (S(t), I(t), A(t)): t \geq 0 \}$. The Markov chain $\mathcal{X}$ describes the evolution of the numbers of susceptible and infectious cases over time, along with an extra component ($A(t)$), which accounts for the level associated with the application of control measures. The number of removed cases ($R(t)$) is omitted in the description of  $\mathcal{X}$, as its values are determined from the components of the Markov chain under the assumption of a constant population, $N$.

The state space of $\mathcal{X}$ is $S = S_0 \cup S_1$, where
\begin{align*}
S_0 &= \{(s,i,0): s\in\{0,\ldots,N-1\},\; i\in\{0,\ldots,\min\{u_A,N-s\}\}\},\\
S_1 &= \{(s,i,1): s\in\{0,\ldots,N-l_A-1\},\; i\in\{l_A+1,\ldots,N-s\}\}.
\end{align*}
The non-zero transition rates of the generator matrix $\mathbf{Q} = ( q_{(s,i,a),(s',i', a')} \colon  (s,i,a),$ $(s',i',a') \in S )$ of $\mathcal{X}$ are given by 
\begingroup
\setlength{\arraycolsep}{4pt}
\renewcommand{\arraystretch}{1.1}
{\scriptsize
\[
q_{(s,i,a),(s',i',a')} =
\left\{
\begin{array}{l@{\ \ }l@{\ \ }l}
\beta^{(0)}\,s\,i, & \text{if } a=0 ,\ (s',i',a')=(s-1,i+1,0), & \begin{array}[t]{@{}l@{}} s\in\{1,\ldots,N-1\},\\ i\in\{1,\ldots,\min\{u_A-1,N-s\}\},\end{array}\\
\beta^{(0)}\,s\,u_A, & \text{if } (i,a)=(u_A,0) ,\ (s',i',a')=(s-1,u_A+1,1), & s\in\{1,\ldots,N-u_A\},\\
\beta^{(1)}\,s\,i, & \text{if } a=1 ,\ (s',i',a')=(s-1,i+1,1), & \begin{array}[t]{@{}l@{}} s\in\{1,\ldots,N-l_A-1\},\\ i\in\{l_A+1,\ldots,N-s\},\end{array}\\
\gamma\, i, & \text{if } a=0 ,\ (s',i',a')=(s,i-1,0), & \begin{array}[t]{@{}l@{}} s\in\{0,\ldots,N-1\},\\ i\in\{1,\ldots,\min\{u_A,N-s\}\},\end{array}\\
\gamma\, i, & \text{if } a=1 ,\ (s',i',a')=(s,i-1,1), & \begin{array}[t]{@{}l@{}} s\in\{0,\ldots,N-l_A-2\},\\ i\in\{l_A+2,\ldots,N-s\},\end{array}\\
\gamma\,(l_A+1), & \text{if } (i,a)=(l_A+1,1) ,\ (s',i',a')=(s,l_A,0), & s\in\{0,\ldots,N-l_A-1\},\\
-\,q_{s,i,a}, & \text{if } (s',i',a')=(s,i,a), & (s,i,a)\in S,
\end{array}
\right.
\]
}
\endgroup
where $q_{s,i,a}=(\beta^{(a)}s+\gamma)\,i$, for $(s,i,a)\in S$. 

\subsection{Transition rate matrix}
Since the absence of infectious cases indicates the end of the outbreak and there are no external sources of infection that can trigger a secondary wave, the set of absorbing states is $L_a=\{(0,0,0),(1,0,0),\ldots,(N-1,0,0)\}$, with cardinality $|L_a|=N$. The set of transient states can be arranged into levels, with respect to the number of susceptible individuals, i.e., $S_T = \bigcup_{s=0}^{N-1}L_s$, where $L_s$ corresponds to $s$ susceptible individuals. According to the number of susceptible cases, level $L_s$ takes one of the following forms, where the states of each sublevel are ordered by increasing number of infectious individuals:
\\
\\
a) if $s\in\{0,\ldots,\min\{N-u_A,N-l_A-1\}\}$, then $L_s=L_s^{(0)} \cup L_s^{(1)}$, with $L_s^{(0)} = \{(s,1,0),$ $(s,2,0),$ $\ldots,$ $(s,u_A,0)\}$ and $L_s^{(1)} = \{(s,l_A+1,1), (s,l_A+2,1), \ldots, (s,N-s,1)\}$,
\\
\\
b) if $s\in\{N-u_A+1,\ldots,N-l_A-1\}$, then $L_s=L_s^{(0)} \cup L_s^{(1)}$, with $L_s^{(0)} = \{(s,1,0),$ $(s,2,0),$ $\ldots,$ $(s,N-s,0)\}$ and $L_s^{(1)} = \{(s,l_A+1,1), (s,l_A+2,1), \ldots, (s,N-s,1)\}$,
\\
\\
c) if $s\in\{N-l_A,\ldots,N-1\}$, then $L_s=L_s^{(0)}$, with $L_s^{(0)} = \{(s,1,0), (s,2,0), \ldots, (s,N-s,0)\}$.
\\
\\
Hence, $|L_s^{(0)}|={d^{(0)}_{s}}$ for $s\in\{0,\ldots,N-1\}$ and $|L_s^{(1)}|={d^{(1)}_{s}}$ for $s\in\{0,\ldots,N-l_A-1\}$, where ${d^{(0)}_{s}}=\min\{N-s,u_A\}$ and ${d^{(1)}_{s}}=N-s-l_A$. 

Following the aforementioned partition of the state space into the sets of absorbing and transient states, and considering that the number of susceptible cases can only decrease during the progression of the outbreak,  the transition rate matrix takes the following lower block-triangular form, namely

\begin{equation}\label{2}
\mathbf{Q} =
\begin{pmatrix}
\mathbf{0}      & \mathbf{0}      & \mathbf{0}      & \mathbf{0}      & \cdots & \mathbf{0}   & \mathbf{0}   \\
\mathbf{Q}_{0,a}& \mathbf{Q}_{0,0}& \mathbf{0}      & \mathbf{0}      & \cdots & \mathbf{0}   & \mathbf{0}   \\
\mathbf{Q}_{1,a}& \mathbf{Q}_{1,0}& \mathbf{Q}_{1,1}& \mathbf{0}      & \cdots & \mathbf{0}   & \mathbf{0}   \\
\mathbf{Q}_{2,a}& \mathbf{0}&  \mathbf{Q}_{2,1} & \mathbf{Q}_{2,2}& \cdots & \mathbf{0}   & \mathbf{0}   \\
\vdots          & \vdots          & \vdots          & \vdots          & \ddots & \vdots       & \vdots       \\
\mathbf{Q}_{N-2,a}& \mathbf{0}    & \mathbf{0}      & \mathbf{0}      & \cdots & \mathbf{Q}_{N-2,N-2} & \mathbf{0} \\
\mathbf{Q}_{N-1,a}& \mathbf{0}    & \mathbf{0}      & \mathbf{0}      & \cdots & \mathbf{Q}_{N-1,N-2} & \mathbf{Q}_{N-1,N-1}
\end{pmatrix}.
\end{equation}
The dimensions of the null blocks in \eqref{2} follow from those of the levels. The submatrices $\mathbf{Q}_{s,s}$ correspond to transition rates that do not induce a decrease in the number of susceptible individuals. Moreover, these submatrices have a block-triangular form which originates from the levels that correspond to the existence of control measures. On the other hand, $\mathbf{Q}_{s,s-1}$ is associated with the infection of susceptible individuals, which leads to their transition to the compartment of infectious cases. Specifically, 
\begin{align*}
\mathbf{Q}_{s,s} &=
\begin{pmatrix}
\mathbf{A}^{0,0}_{s} & {\mathbf{0}_{{d^{(0)}_{s}}\times {d^{(1)}_{s}}}} \\
\mathbf{A}^{1,0}_{s} & \mathbf{A}^{1,1}_{s}
\end{pmatrix},
\quad s\in\{0,\ldots,N-l_A-1\},\\
\mathbf{Q}_{s,s} &= \mathbf{A}^{0,0}_{s},
\quad s\in\{N-l_A,\ldots,N-1\},\\
\mathbf{Q}_{s,s-1} &=
\begin{pmatrix}
\mathbf{B}^{0,0}_{s} & \mathbf{B}^{0,1}_{s} \\
{\mathbf{0}_{{d^{(1)}_{s}}\times {d^{(0)}_{s-1}}}} & \mathbf{B}^{1,1}_{s}
\end{pmatrix},
\quad s\in\{1,\ldots,N-l_A-1\},\\
\mathbf{Q}_{N-l_A,\,N-l_A-1} &=
\begin{pmatrix}
\mathbf{B}^{0,0}_{N-l_A} & \mathbf{B}^{0,1}_{N-l_A}
\end{pmatrix},\\
\mathbf{Q}_{s,s-1} &= \mathbf{B}^{0,0}_{s},
\quad s\in\{N-l_A+1,\ldots,N-1\}.
\end{align*}
Moreover, for the matrices that connect the transient with the absorbing states, we have
\begin{align*}
\mathbf{Q}_{s,a} &=
\begin{pmatrix}
\mathbf{C}^{0}_{s} \\ {\mathbf{0}_{{d^{(1)}_{s}}\times N}}
\end{pmatrix},
\quad s\in\{0,\ldots,N-l_A-1\},\\
\mathbf{Q}_{s,a} &= \mathbf{C}^{0}_{s},
\quad s\in\{N-l_A,\ldots,N-1\}.
\end{align*}
For a compact representation of the aforementioned blocks, we use the MATLAB-inspired notation diag$([a_1, a_2, \ldots, a_n], h)$ to denote an $(n+|h|)\times(n+|h|)$ matrix with the elements $a_1, a_2, \ldots, a_n$ in the $h$-th up/left to down/right diagonal and zeros in the other entries. For instance, $h=0$ corresponds to the main diagonal, $h=1$ to the first superdiagonal and $h=-1$ to the first subdiagonal. Also, let $\mathbf{e}_{i}(n)$ be a column $n$-vector with 1 in the $i$-th position and 0 elsewhere.
The above submatrices can be written in the diag notation as
\begin{align*}
\mathbf{A}_{s}^{0,0}
&= -(\gamma + \beta^{(0)}s)\cdot \mathrm{diag}\!\left([1,2,3,\ldots,{d^{(0)}_{s}}],0\right)\\
&+\gamma \cdot \mathrm{diag}\!\left([2,3,\ldots,{d^{(0)}_{s}}],-1\right),
\quad s\in\{0,\ldots,N-1\},
\end{align*}
\begin{align*}
\mathbf{A}_{s}^{1,1}
&= -(\gamma + \beta^{(1)}s)\cdot \mathrm{diag}\!\left([l_A+1, l_A+2, \ldots, N-s],0\right)\\
&+ \gamma \cdot \mathrm{diag}\!\left([l_A+2, l_A+3,\ldots, N-s],-1\right),
\quad s\in\{0,\ldots,N-l_A-1\},
\end{align*}
and
\begin{align*}
\mathbf{A}_{s}^{1,0}
= \gamma (l_A+1)\, \mathbf{e}_{1}({d^{(1)}_{s}})\,\mathbf{e}_{l_A}^{\top}({d^{(0)}_{s}}),
\quad s\in\{0,\ldots,N-l_A-1\}.
\end{align*}
In addition, the blocks of the submatrices $\mathbf{Q}_{s,s-1}$ are given by
\begin{equation*}
\mathbf{B}_{s}^{0,0}
= \beta^{(0)} s \cdot\mathrm{diag}\!\left([1,2,3,\ldots,u_A-1],1\right),
\quad s\in\{1,\ldots,N-u_A\},
\end{equation*}
\begin{equation*}
\mathbf{B}_{s}^{0,0}
= \Bigl(\mathbf{0}_{N-s} \quad \beta^{(0)} s \cdot\mathrm{diag}([1,2,3,\ldots,N-s],0)\Bigr),
\quad s\in\{N-u_A+1,\ldots,N-1\},
\end{equation*}
\begin{equation*}
\mathbf{B}_{s}^{1,1}
= \Bigl(\mathbf{0}_{{d^{(1)}_{s}}} \quad \beta^{(1)} s \cdot\mathrm{diag}([l_A+1, l_A+2, \ldots, N-s],0)\Bigr),
\quad s\in\{1,\ldots,N-l_A-1\},
\end{equation*}
where $\mathbf{0}_{n}$ is the zero column $n$-vector and $\mathbf{1}_{n}$ is the column $n$-vector of ones. Furthermore,
\begin{equation*}
\mathbf{B}_{s}^{0,1}
= \beta^{(0)} s \, u_A \, \mathbf{e}_{u_A}(u_A)\,\mathbf{e}_{u_A+1-l_A}^{\top}({d^{(1)}_{s-1}}),
\quad s\in\{1,\ldots,N-u_A\},
\end{equation*}
\begin{equation*}
\mathbf{B}_{s}^{0,1} = \mathbf{0}_{{d^{(0)}_{s}}\times{d^{(1)}_{s-1}}},
\quad s\in\{N-u_A+1,\ldots,N-l_A\}.
\end{equation*}
Finally, for the blocks corresponding to the submatrices that connect the transient with the absorbing states, we obtain
\begin{equation*}
\mathbf{C}_{s}^{0} = \gamma \, \mathbf{e}_{1}\!\left({d^{(0)}_{s}}\right)\mathbf{e}_{s+1}^{\top}\!\left(|{L}_a|\right),
\quad s\in\{0,\ldots,N-1\},
\end{equation*}
where $|{L}_a|=N$. For convenience, an element-wise representation of the aforementioned submatrices is given in Appendix A.
\begin{remark} \label{remark2.1}
Due to the triangular and bidiagonal forms associated with the submatrices of the generator matrix $\mathbf{Q}$, the following results from matrix theory will be used for the derivation of element-wise formulas for the computation of the distributions and moments of interest. 
\\
\\
a) The inverse of a lower block-triangular matrix is given by 
\begin{equation} \label{3}
\begin{pmatrix}
\mathbf{A} & \mathbf{0} \\
\mathbf{C} & \mathbf{D}
\end{pmatrix}^{-1}
=
\begin{pmatrix}
\mathbf{A}^{-1} & \mathbf{0} \\
-\mathbf{D}^{-1}\mathbf{C}\mathbf{A}^{-1} & \mathbf{D}^{-1}
\end{pmatrix}.
\end{equation}
b) The inverse of a rank-1 modification of an invertible matrix is given by the Sherman--Morrison formula
\begin{equation} \label{5}
\left( \mathbf{A} + \mathbf{u}\mathbf{v}^{\top} \right)^{-1}
= \mathbf{A}^{-1} - \frac{\mathbf{A}^{-1}\mathbf{u}\mathbf{v}^{\top}\mathbf{A}^{-1}}
{1 + \mathbf{v}^{\top}\mathbf{A}^{-1}\mathbf{u}},
\end{equation}
provided that $1+\mathbf{v}^{\top}\mathbf{A}^{-1}\mathbf{u}\neq 0$.
\\
c) The inverse of a lower bidiagonal matrix is given by
\begin{equation} \label{6}
\begin{pmatrix}
a_1 \\
b_2 & a_2 \\
& \ddots & \ddots \\
& & b_n & a_n
\end{pmatrix}^{-1}
=
\begin{pmatrix}
1 \\
c_2 & 1 \\
c_3c_2 & c_3 & 1 \\
\vdots & \ddots & \ddots & \ddots \\
c_n c_{n-1}\cdots c_2 & \cdots & c_n c_{n-1} & c_n & 1
\end{pmatrix}
\cdot
\operatorname{diag}\!\left(\frac{1}{a_1},\frac{1}{a_2},\ldots,\frac{1}{a_n}\right),
\end{equation}
where $c_{i} = -\frac{b_{i}}{a_{i}}, i\in\{2,\ldots,n\}$.
\end{remark}

\subsection{Time to extinction}

Following the introduction of the stochastic epidemic model, our objective is the derivation of formulas for the estimation of stochastic descriptors to assess the progression of epidemics, such as the duration of the outbreak (extinction time) and the number of infections until the disease's extinction (total number of infections). For the exploration of the extinction time, we define the random variable 
\[T = \inf\{t \geq 0 : I(t) = 0\}.\]
It should be noted that the disease's extinction is certain, as there are no inflows of infected individuals in the population. Given that we initiate the study of the epidemic from the state $(S(0), I(0), A(0))= (s,i,a) \in S$, we define the LSTs and moments of order $k \in \mathbb{N}$, as follows
\begin{align}
y_{s,i,a}(z) &= \mathbb{E}\!\left[e^{-zT} \,\big|\, S(0)=s,\, I(0)=i,\, A(0)=a\right], 
\quad \text{Re}(z) \geq 0, \label{eq2} \\[6pt]
m^{(k)}_{s,i,a} &= \mathbb{E}\!\left[T^{k} \,\big|\, S(0)=s,\, I(0)=i,\, A(0)=a\right],  
\quad k \in \mathbb{N}. \label{eq3}
\end{align}

We have $y_{s,i,a}(0)=1$ and hence $m^{(0)}_{s,i,a}=1$, while for $(s,0,0) \in {L}_a$, we have $m^{(k)}_{s,0,0}=0$, for $k\in\mathbb{N}$ and $y_{s,0,0}(z)=1$. Theorem \ref{th1} describes the computation of the quantities presented in Equation \eqref{eq2} for every $(s,i,a) \in S_T$. 

\begin{theorem} \label{th1}
The LSTs of the time to extinction can be computed recursively with respect to the number of susceptible cases. For $s=0$, we have
\begin{equation*}
y_{0,i,a} (z)=\frac{\gamma^i i!}{\prod_{j=1}^i \bigl(z+\gamma j\bigr)}, \quad (0,i,a)\in S_T.
\end{equation*}
Furthermore, if the number of susceptible individuals is non-zero, the LSTs for the level $L_s^{(0)}$ can be computed recursively for $s\in\{1,\ldots,N-1\}$, as
\begin{equation} \label{eq10}
\begin{aligned}
y_{s,i,0}(z)
&=\beta^{(0)}s
\sum_{j=1}^{\min\{i,u_A-1\}}
\frac{\gamma^{\,i-j}\displaystyle\prod_{t=j}^{i} t}{\displaystyle\prod_{t=j}^{i}\bigl(z+q_{s,t,0}\bigr)}\,
y_{s-1,j+1,0}(z) \\
&+\delta_{i,u_A}
\frac{\beta^{(0)}s\,u_A}{\,z+q_{s,u_A,0}\,}\,
y_{s-1,u_A+1,1}(z)
+ \frac{\gamma^{\,i}\,i!}{\displaystyle\prod_{j=1}^{i}\bigl(z+q_{s,j,0}\bigr)}, \quad i\in\{1,\ldots,d^{(0)}_{s}\},
\end{aligned}
\end{equation}
where $\delta_{i,j}$ is the Kronecker delta. For level $L_s^{(1)}$, $s\in\{1,\ldots,N-l_A-1\}$, they can be computed according to
\begin{equation} \label{eq11}
\begin{aligned}
y_{s,i,1}(z) &= \beta^{(0)}s\sum_{j=1}^{l_A} D_{ij}\,y_{s-1,j+1,\delta_{j,u_A}}(z) \\
&+\beta^{(1)}s\sum_{j=l_A+1}^{i}
\frac{\gamma^{\,i-j}\,\displaystyle\prod_{t=j}^{i}t}{\displaystyle\prod_{t=j}^{i}\bigl(z+q_{s,t,1}\bigr)}\,y_{s-1,j+1,1}(z)\\
&+\frac{\gamma^{\,l_A}\,l_A!}{\displaystyle\prod_{j=1}^{l_A}\bigl(z+q_{s,j,0}\bigr)}\; \frac{\gamma^{\,i-l_A}\,\displaystyle\prod_{j=1}^{i-l_A}(l_A+j)}{\displaystyle\prod_{j=1}^{i-l_A}\bigl(z+q_{s,l_A+j,1}\bigr)},
\quad i\in\{l_A+1,\ldots,N-s\},
\end{aligned}
\end{equation}
where
\begin{equation*}
D_{ij}=\prod_{t=1}^{i-l_A}\frac{\gamma\,(l_A+t)}{\,z+q_{s,l_A+t,1}\,} \cdot
\prod_{t=j}^{l_A}\frac{t}{\,z+q_{s,t,0}\,}\;\gamma^{\,l_A-j}, \quad i\in\{l_A+1,\ldots,N-s\}, \quad j\in\{1,\ldots,l_A\}.
\end{equation*}
Note that $\delta_{j,u_A}=1$ only if $l_A=u_A$ and $j=u_A$, i.e., when the infection activates the control measures. 
\end{theorem}

\begin{proof}
Firstly, we assemble the LSTs corresponding to the set of transient states in a vector, namely
$\mathbf{y}(z) = [\mathbf{y}_0(z), \mathbf{y}_1(z), \ldots, \mathbf{y}_{N-1}(z)]^{\top}$, where $\mathbf{y}_s(z)=[\mathbf{y}_s^{(0)}(z), \mathbf{y}_s^{(1)}(z)]^{\top}$ for $s\in\{0,\ldots,N-l_A-1\}$ and $\mathbf{y}_s(z)=[\mathbf{y}_s^{(0)}(z)]$ for $s\in\{N-l_A,\ldots,N-1\}$. Conditioning on the first transition out of the current state $(s,i,a) \in S_T$ and next assembling the produced formulas in matrix form, we obtain the formula
\begin{gather*}
\begin{pmatrix} z\mathbf{I}-\mathbf{Q}_{0,0}& \mathbf{0} & \mathbf{0} & \cdots & \mathbf{0} \\ -\mathbf{Q}_{1,0}& z\mathbf{I}-\mathbf{Q}_{1,1}& \mathbf{0} & \cdots & \mathbf{0} \\ \mathbf{0} &-\mathbf{Q}_{2,1} & z\mathbf{I}-\mathbf{Q}_{2,2}& \cdots & \mathbf{0} \\ \vdots & \vdots & \vdots & \ddots & \vdots \\ \mathbf{0} & \mathbf{0} & \mathbf{0} & \cdots & z\mathbf{I}-\mathbf{Q}_{N-1,N-1} \end{pmatrix} \begin{pmatrix} \mathbf{y}_0(z) \\ \mathbf{y}_1(z) \\ \mathbf{y}_2(z) \\ \vdots \\ \mathbf{y}_{N-1}(z) \end{pmatrix}= \begin{pmatrix} \mathbf{Q}_{0,a}\mathbf{1}_{|L_a|} \\ \mathbf{Q}_{1,a}\mathbf{1}_{|L_a|} \\ \mathbf{Q}_{2,a}\mathbf{1}_{|L_a|} \\ \vdots \\ \mathbf{Q}_{N-1,a}\mathbf{1}_{|L_a|} \end{pmatrix}.
\end{gather*}
Hence, considering the number of susceptible cases and the structure of this matrix expression, we obtain 
\begin{equation} \label{13}
(z\mathbf{I}-\mathbf{Q}_{0,0})\,\mathbf{y}_0(z)=\mathbf{Q}_{0,a}\mathbf{1}_{|{L}_a|},
\end{equation}
and
\begin{equation} \label{14}
(z\mathbf{I}-\mathbf{Q}_{s,s})\,\mathbf{y}_s(z)=\mathbf{Q}_{s,s-1}\mathbf{y}_{s-1}(z)+\mathbf{Q}_{s,a}\mathbf{1}_{|{L}_a|}, \quad s\in\{1,\ldots,N-1\}. 
\end{equation} 

By \eqref{3} and \eqref{13}, the first block of $\mathbf{y}_0(z)$ is $(z\mathbf{I}-\mathbf{A}_0^{0,0})^{-1}\mathbf{C}_0^{0}\mathbf{1}_{|{L}_a|}$, so that
\begin{equation}
\mathbf{y}_0^{(0)}(z)=\gamma\,(z\mathbf{I}-\mathbf{A}_0^{0,0})^{-1}\mathbf{e}_1(u_A),
\end{equation}
since $u_A<N$. Using property \eqref{6} for the inversion of lower bidiagonal matrices, we obtain
\begin{equation} \label{19}
y_{0,i,0}(z)=\frac{\gamma^{i}\, i!}{\displaystyle\prod_{j=1}^{i}\bigl(z+q_{0,j,0}\bigr)}, \qquad i\in\{1,\ldots,u_A\}.
\end{equation}

Moreover, according to \eqref{3} and \eqref{13}, for the ${L}_{0}^{(1)}$ level, we have
\begin{equation} 
\mathbf{y}_0^{(1)}(z)=(z\mathbf{I}-\mathbf{A}_0^{1,1})^{-1}\,\mathbf{A}_0^{1,0}\,(z\mathbf{I}-\mathbf{A}_0^{0,0})^{-1}\,\mathbf{C}_0^{0} \mathbf{1}_{|{L}_a|}.
\end{equation}

Since $\mathbf{A}_0^{1,0}$ has a single non-zero entry, $\gamma(l_A+1)$, in its first row and $l_A$-th column, and $\mathbf{C}_0^{0}\mathbf{1}_{|{L}_a|}=\gamma\,\mathbf{e}_1(u_A)$, this expression involves only the element of $(z\mathbf{I}-\mathbf{A}_0^{0,0})^{-1}$ in the $l_A$-th row and first column and the first column of $(z\mathbf{I}-\mathbf{A}_0^{1,1})^{-1}$. Using \eqref{6} for both, we obtain
\begin{equation} \label{24}
y_{0,i,1}(z)=\frac{\gamma^{\,l_A}\,l_A!}{\displaystyle\prod_{j=1}^{l_A}(z+q_{0,j,0})}\;
\frac{\gamma^{\,i-l_A}\displaystyle\prod_{j=1}^{i-l_A}(l_A+j)}{\displaystyle\prod_{j=1}^{i-l_A}(z+q_{0,l_A+j,1})},\quad i\in\{l_A+1,\ldots,N\}.
\end{equation}

Since $q_{0,i,0}$ and $q_{0,i,1}$ are equal to $\gamma i$, \eqref{19} and \eqref{24} reduce to the expression for $y_{0,i,a}(z)$ given in Theorem~\ref{th1}.
For brevity, the corresponding procedure for computing the LSTs, when the number of susceptible individuals is non-zero, is presented in Appendix B using the results presented in Remark \ref{remark2.1}.
\end{proof}

\begin{remark}
Compared with the matrix-based formulation in Equations \eqref{13}--\eqref{14}, the recursive relations in Equations \eqref{eq10} and \eqref{eq11} are significantly more efficient in both memory and computation. 
Indeed, if the transient-state space has size $|S_T| = O(N^2)$, then an explicit dense matrix implementation of these equations requires $O(|S_T|^2)=O(N^4)$ memory and $O(|S_T|^3)=O(N^6)$ operations under a naive dense solver. 
By contrast, \eqref{eq10} and \eqref{eq11} do not require the construction of the global matrix and can instead be evaluated through recursive scalar updates. 
Consequently, their memory complexity is reduced to $O(N^2)$ in a full implementation, and to $O(N)$ if only consecutive recursion levels are stored. Their computational burden is at most $O(N^3)$ for the computation of the LSTs for every initial state.
\end{remark}

Next, since computing the respective moments is necessary to extract important information about the behavior of the examined random variable, we provide recursive formulas for the computation of the moments of the extinction time of any order $k$. Recall that $\mathbf{m}_s^{(k)}=(-1)^k\,\mathbf{y}_s^{(k)}(0)$, for $s\in\{0,\ldots,N-1\}$ and $k\in\mathbb{N}$. First, for $s=0$, we have
\begin{equation}\label{34}
\mathbf{m}_0^{(k)} = k\,(-\mathbf{Q}_{0,0})^{-1}\, \mathbf{m}_0^{(k-1)}, \quad k\in\mathbb{N},
\end{equation}
while for $s\in\{1,\ldots,N-1\}$,
\begin{equation}\label{35}
\mathbf{m}_s^{(k)} = (-\mathbf{Q}_{s,s})^{-1} \mathbf{Q}_{s,s-1}\, \mathbf{m}_{s-1}^{(k)} + k\,(-\mathbf{Q}_{s,s})^{-1} \mathbf{m}_s^{(k-1)}, \quad k\in\mathbb{N}.
\end{equation}

By \eqref{3}, Equation \eqref{34} splits into
\begin{equation}\label{37}
\mathbf{m}_0^{(0),(k)} = -\,k\,(\mathbf{A}_0^{0,0})^{-1}\,\mathbf{m}_0^{(0),(k-1)},
\end{equation}
and 
\begin{equation}\label{38}
\mathbf{m}_0^{(1),(k)} = k\,(\mathbf{A}_0^{1,1})^{-1}\,\mathbf{A}_0^{1,0}\,(\mathbf{A}_0^{0,0})^{-1}\,\mathbf{m}_0^{(0),(k-1)}
\;-\; k\,(\mathbf{A}_0^{1,1})^{-1}\,\mathbf{m}_0^{(1),(k-1)}.
\end{equation}
Writing \eqref{37} element-wise leads to 
\begin{equation}\label{39}
m_{0,i,0}^{(k)}=k\sum_{j=1}^{i}\frac{m_{0,j,0}^{(k-1)}}{\gamma j}, 
\qquad i\in\{1,\ldots,u_A\},
\end{equation}
and for \eqref{38} we have
\begin{equation}\label{40}
m_{0,i,1}^{(k)} = \frac{k}{\gamma}
\left(\sum_{j=l_A+1}^{i}\frac{m_{0,j,1}^{(k-1)}}{\,j\,} + \sum_{j=1}^{l_A}\frac{m_{0,j,0}^{(k-1)}}{\,j\,}
\right), \qquad i\in\{l_A+1,\ldots,N\}.
\end{equation}
As a result, from Equations \eqref{37}–\eqref{40} we obtain stable recursive formulas for the entire vector
$\mathbf{m}_0^{(k)}$ for any $k\in\mathbb{N}$. Moreover, $\mathbf{m}_s^{(0)}=\mathbf{1}_{|{L}_s|}$, since this quantity is the probability that the epidemic goes extinct in finite time. Therefore, using Equation \eqref{35}, we can compute the moments $\mathbf{m}_s^{(k)}$ for $s\in\{1,\ldots,N-1\}$.

Element-wise expressions for the entries $m_{s,i,a}^{(k)}$, for $(s,i,a)\in S_T$ and $k\in\mathbb{N}$, can be retrieved by following the same steps as in the proof of Theorem \ref{th1}. Indeed, the term
$-\mathbf{Q}_{s,s}^{-1}\mathbf{Q}_{s,s-1}\mathbf{m}_{s-1}^{(k)}$ can be treated as in the case of $(z\mathbf{I}-\mathbf{Q}_{s,s})^{-1}\,\mathbf{Q}_{s,s-1}\,\mathbf{y}_{s-1}(z)$, while the term $k(-\mathbf{Q}_{s,s}^{-1})\mathbf{m}_s^{(k-1)}$ is handled similarly to the term $-\mathbf{Q}_{s,s}^{-1}\mathbf{Q}_{s,a}\mathbf{1}_{|{L}_a|}$ of Equation \eqref{14}, using all the columns of $\mathbf{Q}_{s,s}^{-1}$ instead of only the first.

\subsection{Total number of infections}

Following the derivation of formulas for computing measures related to a time-related stochastic descriptor, we now focus on estimating a size-related characteristic, specifically the total number of infections, denoted by the random variable $N^I$, which counts the infections after time 0 and excludes the initial infectious individuals. 

Considering that we initiate the examination of the phenomenon from the initial state $(s,i,a) \in S$, $N^{I}_{s,i,a}$ takes values in $\{0,\ldots,s\}$. In order to introduce formulas for the computation of the probability distribution and moments of this random variable, we define the generating function 
\begin{align} \label{41}
g_{s,i,a}(x) &= \mathbb{E}[x^{N^{I}} \,\big|\, S(0)=s,\, I(0)=i,\, A(0)=a] \nonumber\\
&= \sum_{n=0}^{s} x^n \, \mathbb{P}(N^{I}_{s,i,a} = n),
\end{align}
for $(s,i,a) \in S$. The exploration of the generating functions enables the computation of quantities of interest, such as the factorial moments 
\begin{align} \label{42}
M^{k}_{s,i,a} = \mathbb{E}[N^{I}(N^{I}-1)...(N^{I}-k+1)\,\big|\, S(0)=s,\, I(0)=i,\, A(0)=a], \quad k\in\mathbb{N},    
\end{align}
and the probabilities that $n$ infections will occur until the disease extinction, i.e.
\begin{align} \label{43}
p_{s,i,a}(n) = \mathbb{P}(N^{I}=n\,\big|\, S(0)=s,\, I(0)=i,\, A(0)=a), \quad n\in\{0,\ldots,s\}.  
\end{align}
It should be noted that $g_{s,i,a}(1)=1$, that is, $M^{0}_{s,i,a}=1$, for $(s,i,a) \in S$, while $M^{k}_{s,0,0}=0$, for $k\in\mathbb{N}$, due to the eradication of the disease. Finally, $p_{s,0,0}(n) = \delta_{n,0}$, for $n\in\{0,\ldots,s\}$. In Theorem \ref{th2}, formulas for computing the generating functions associated with the number of (additional) infections until the end of the outbreak are provided. 
\begin{theorem}\label{th2}
The generating functions for the number of infections until the end of the outbreak can be computed recursively with respect to the number of susceptible cases. Initially, $g_{0,i,a}(x)=1$, for $(0,i,a)\in S_T$.
Additionally,  for the level ${L}_s^{(0)}$, $s\in\{1,\ldots,N-1\}$, the generating functions can be determined using
\begin{equation}\label{eq45}
\begin{aligned}
g_{s,i,0}(x)
&=x\frac{\beta^{(0)}s}{\gamma+\beta^{(0)}s}\sum_{j=1}^{\min\{i,u_A-1\}}
\Bigl(\frac{\gamma}{\gamma+\beta^{(0)}s}\Bigr)^{i-j}
g_{s-1,j+1,0}(x) \\
&+ x\,\delta_{i,u_A}\frac{\beta^{(0)}s}{\gamma+\beta^{(0)}s}\,g_{s-1,u_A+1,1}(x)
+\Bigl(\frac{\gamma}{\gamma+\beta^{(0)}s}\Bigr)^i, \quad i\in\{1,\ldots,{d^{(0)}_{s}}\},
\end{aligned}
\end{equation}
while, for level ${L}_s^{(1)}$, $s\in\{1,\ldots,N-l_A-1\}$, using
\begin{equation}\label{eq46}
\begin{aligned}
g_{s,i,1}(x) &= x\frac{\beta^{(0)}s}{\gamma+\beta^{(0)}s}\sum_{j=1}^{l_A}  G_{ij}\, g_{s-1,j+1,\delta_{j,u_A}}(x)  \\
&+x\frac{\beta^{(1)}s}{\gamma+\beta^{(1)}s} \sum_{j=l_A+1}^{i}
\Bigl(\frac{\gamma}{\gamma+\beta^{(1)}s}\Bigr)^{i-j}g_{s-1,j+1,1}(x) \\
&+\Bigl(\frac{\gamma}{\gamma+\beta^{(0)}s}\Bigr)^{l_A} \Bigl(\frac{\gamma}{\gamma+\beta^{(1)}s}\Bigr)^{i-l_A},
\quad i\in\{l_A+1,\ldots,N-s\},
\end{aligned}
\end{equation}
\noindent where
\begin{equation*}
G_{ij}=\Bigl(\frac{\gamma}{\gamma+\beta^{(1)}s}\Bigr)^{i-l_A}\;\Bigl(\frac{\gamma}{\gamma+\beta^{(0)}s}\Bigr)^{l_A-j}, \quad i\in\{l_A+1,\ldots,N-s\}, \quad j\in\{1,\ldots,l_A\}.
\end{equation*}
\end{theorem}

\begin{proof} By first-step analysis, we obtain
\begin{equation} \label{47}
\mathbf{g}_0(x)=\mathbf{1}_{|{L}_0|}
\end{equation}
and
\begin{equation} \label{50}
\mathbf{g}_{s}(x)=-x\mathbf{Q}_{s,s}^{-1}\mathbf{Q}_{s,s-1}\,\mathbf{g}_{s-1}(x)-\mathbf{Q}_{s,s}^{-1}\mathbf{Q}_{s,a}\mathbf{1}_{|{L}_a|},
\quad s\in\{1,\ldots,N-1\}.
\end{equation}

\noindent Following a similar process to that of the proof of Theorem \ref{th1}, we first construct element-wise expressions for the derivation of $g_{0,i,a}(x)$, for $(0,i,a)\in S_T$. Next, since we know the elements of $\mathbf{g}_0(x)$, computing the remaining generating functions recursively with respect to the number of susceptible cases is feasible. This follows from \eqref{50}, according to which the vector $\mathbf{g}_s(x)$ is linearly related to $\mathbf{g}_{s-1}(x)$, which corresponds to states with one susceptible individual fewer. Finally, the element-wise expressions \eqref{eq45} and \eqref{eq46} follow by examining the two terms on the right-hand side of \eqref{50} separately and then combining the outcomes.  
\end{proof}

Besides the recursive expressions for the generating functions, we can also
derive numerically stable, element-wise formulas for the probabilities that
exactly $n$ infections occur by the end of the outbreak. First, for $s=0$, it is immediate that $p_{0,i,a}(0)=1$. Moreover, after setting $x=0$ in \eqref{50}, we obtain $\mathbf{p}_s(0)=-\mathbf{Q}_{s,s}^{-1}\mathbf{Q}_{s,a}\mathbf{1}_{|{L}_a|}$, or $p_{s,i,0}(0)=\Bigl(\frac{\gamma}{\gamma+\beta^{(0)}s}\Bigr)^i$ and $p_{s,i,1}(0)=\Bigl(\frac{\gamma}{\gamma+\beta^{(1)}s}\Bigr)^{i-l_A}\Bigl(\frac{\gamma}{\gamma+\beta^{(0)}s}\Bigr)^{l_A}$. Finally, we have
\begin{equation}
\mathbf{p}_s(n)=-\mathbf{Q}_{s,s}^{-1}\mathbf{Q}_{s,s-1}  \mathbf{p}_{s-1}(n-1), \quad s\in\{1,\ldots,N-1\}, \quad n\in\{1,\ldots,s\},
\end{equation}
which resembles the term $(z\mathbf{I}-\mathbf{Q}_{s,s})^{-1}\mathbf{Q}_{s,s-1}\mathbf{y}_{s-1}(z)$ of \eqref{14}. Hence, by applying the approach used for the LSTs of the extinction time, one likewise obtains stable recursive formulas. 

\begin{theorem}
The following element-wise expressions can be retrieved for the two levels, for $s\in\{1,\ldots,N-1\}$ and $n\in\{1,\ldots,s\}$, namely
\begin{equation*}
\begin{aligned}
p_{s,i,0}(n)
&=\frac{\beta^{(0)}s}{\gamma+\beta^{(0)}s}
\sum_{j=1}^{\min\{i,u_A-1\}}
\left(\frac{\gamma}{\gamma+\beta^{(0)}s}\right)^{i-j}
\,p_{s-1,j+1,0}(n-1) \\
&+\delta_{i,u_A}\frac{\beta^{(0)}s}{\gamma+\beta^{(0)}s}\,
p_{s-1,u_A+1,1}(n-1),
\quad i\in\{1,\ldots,{d^{(0)}_{s}}\},
\end{aligned}
\end{equation*}
and, for $s\in\{1,\ldots,N-l_A-1\}$,
\begin{equation*}
\begin{aligned}
p_{s,i,1}(n) &= \frac{\beta^{(0)}s}{\gamma+\beta^{(0)}s}\sum_{j=1}^{l_A} G_{ij}\,p_{s-1,j+1,\delta_{j,u_A}}(n-1)  \\
&+\frac{\beta^{(1)}s}{\gamma+\beta^{(1)}s}\!\sum_{j=l_A+1}^{i}
\Biggl(\frac{\gamma}{\gamma+\beta^{(1)}s}\Biggr)^{i-j}\,p_{s-1,j+1,1}(n-1), \quad i\in\{l_A+1,\ldots,N-s\},
\end{aligned}
\end{equation*}
where $G_{ij}$ is given in Theorem \ref{th2}.
\end{theorem}

\section{Application to the 2024–2025 measles outbreak in Ireland} \label{Results}
Measles is an extremely contagious airborne viral disease. Infectious particles can remain suspended in the air and viable on surfaces for up to two hours. Clinical concern is greatest for unvaccinated young children, pregnant individuals and the immunocompromised. While many countries have interrupted endemic transmission, measles remains common in parts of Africa, the Middle East, and Asia and continues to seed outbreaks elsewhere through travel. In Europe, transmission resurges when vaccine coverage falls below the herd-immunity threshold. Local vaccine hesitancy creates susceptibility that enables rapid spread despite overall high national coverage.

\subsection{Parameter estimation}
We use the weekly numbers of notified measles cases in Ireland, which are publicly available from the Health Protection Surveillance Centre (HPSC) at \url{https://notifiabledisease.hpsc.ie/}. The observation period runs from week~6 of 2024, when the first case was notified, to week~28 of 2025, leading to an observation period of $W=75$ weeks.

For the purposes of this study, we initialize the system at the start of an outbreak with $R(0)=0$. As in \cite{Bettencourt2009} and \cite{Kypraios2009}, we treat the size $N$ of the population involved in the outbreak, and hence the initial susceptible count $S(0)=N-I(0)$, as an estimable parameter. This is warranted because the specific measles outbreak affected only a small share of the country's population. Thus, the susceptible compartment should represent a limited fraction of the population rather than the entire country. The size of this subpopulation, which consists mainly of unvaccinated individuals, is not recorded in surveillance data and overestimating it can lead to incorrect conclusions \citep{Artalejo2010a,Namiki_2022}.

We calibrate the parameters with a deterministic discrete-time SIR approximation and a Poisson observation model, using maximum likelihood with box constraints. The estimates are then used in the Markov chain $\mathcal{X}$. This transfer is an approximation and not likelihood inference for $\mathcal{X}$. Let
$\mathbf{\theta}=(\lambda,\gamma,I(0),N)$ and let \( \mu_t(\theta)\) denote the mean weekly incidence of this approximation in week
\(t\in\{2,\dots,W\}\), given by the discrete-time SIR equations $S_t=S_{t-1}-\mu_t(\theta)$ and $I_t=I_{t-1}+\mu_t(\theta)-(1-e^{-\gamma})\,I_{t-1}$, with $\mu_t(\theta)=S_{t-1}\bigl(1-e^{-\lambda I_{t-1}/N}\bigr)$, $S_1=N-I(0)$ and $I_1=I(0)$, where $\lambda$ is the transmission rate per infectious individual. We model the observed counts \(y_t\), for $t\in\{2,\ldots,W\}$, as conditionally independent
given \(\theta\) with mean \(\mu_t(\theta)\), so that the log-likelihood is
\[
\ell(\theta)=\sum_{t=2}^{W} \log f\big(y_t \mid \mu_t(\theta)\big),
\]
where \(f(\cdot\mid \mu)\) is a Poisson likelihood function. We minimize $-\ell(\theta)$ using the L-BFGS method \citep{Liu1989}. 

We ran this method from 108 starting points and checked the best solution with the Nelder--Mead method. Following the aforementioned approach, we obtain $\hat{\lambda}=0.2$, $\hat{\gamma}=0.1$, $\hat{I}(0)=6.3$ and $\hat{N}=324.6$, i.e.,  $\hat{S}(0)=318.3$, with a negative log-likelihood value of 171.4. The fitted model reproduces the 255 cases notified after the first week. The corresponding continuous-time SIR model has basic reproduction number $\hat{\lambda}/\hat{\gamma}\approx 2.0$. Since the fitted rates are measured per week, $\gamma$ acts as an effective removal rate of the outbreak and not as the biological recovery rate of measles. The application should therefore be read as an illustrative calibration to the observation curve. Accordingly, in the Markov chain $\mathcal{X}$ we round $\hat{N}$ and $\hat{I}(0)$ to integers and take $N=325$ and $(S(0),I(0),A(0))=(319,6,0)$. Since the fitted model has frequency-dependent transmission, the infection rate per infectious--susceptible pair is $\beta^{(0)}=\hat{\lambda}/N$.

\subsection{Exploring the impact of control policies}
To our knowledge, no large-scale control policies targeting the trajectory of infectious cases have been evaluated for this outbreak. We therefore examine a range of control-policy scenarios that vary in both timing ($l_A$ and $u_A$) and stringency. We compare the effectiveness of these measures in terms of the expected time to extinction and the total number of infections, and we report the corresponding standard deviations to quantify uncertainty in the results.

Specifically, we compare two levels of policy stringency, one corresponding to a 25\% decrease in the infection rate (minor: $\beta^{(1)}=0.75\beta^{(0)}$) and the other to a decrease of 50\% (major: $\beta^{(1)}=0.5\beta^{(0)}$), together with the original scenario without control ($\beta^{(1)}=\beta^{(0)}$). We examine all six combinations that result from the selection of $u_A \in \{16,32,65\}$ and $l_A \in \{6,16\}$, i.e., approximately 5\%, 10\% and 20\% of $N=325$ for $u_A$ and 2\% and 5\% for $l_A$. For each policy, the means and standard deviations of the extinction time and of the total number of infections, as well as the distribution of the latter, are computed from the state $(319,6,0)$ with the results of Sections 2.3 and 2.4. 

\begin{figure}[H]
  \centering
  \includegraphics[width=0.7\linewidth]{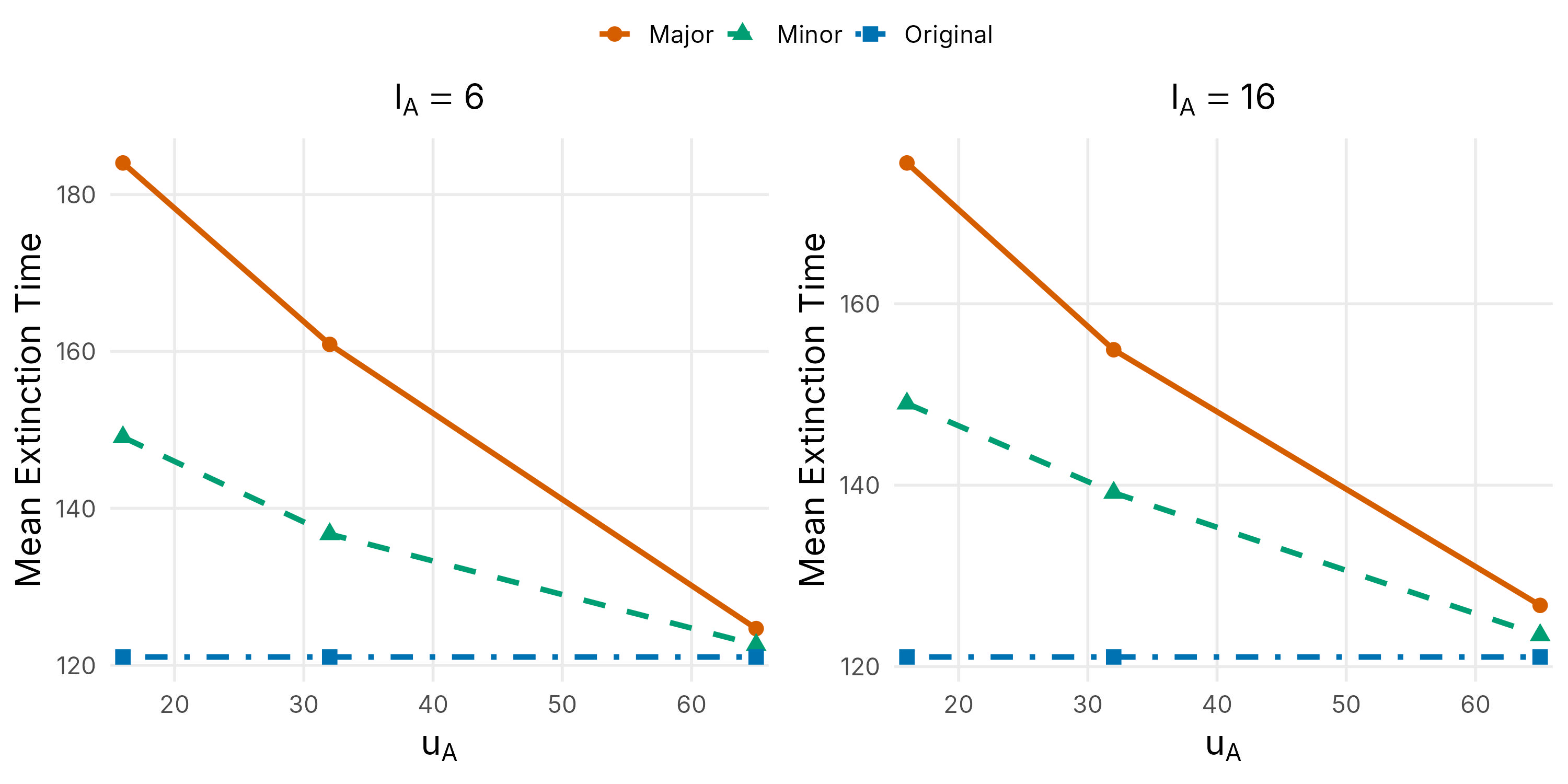}
  \caption{Expected epidemic duration considering six combinations of control policy thresholds and three scenarios of transmission (major, minor, original)}
  \label{fig:1}
\end{figure}

\begin{figure}[H]
  \centering
  \includegraphics[width=0.7\linewidth]{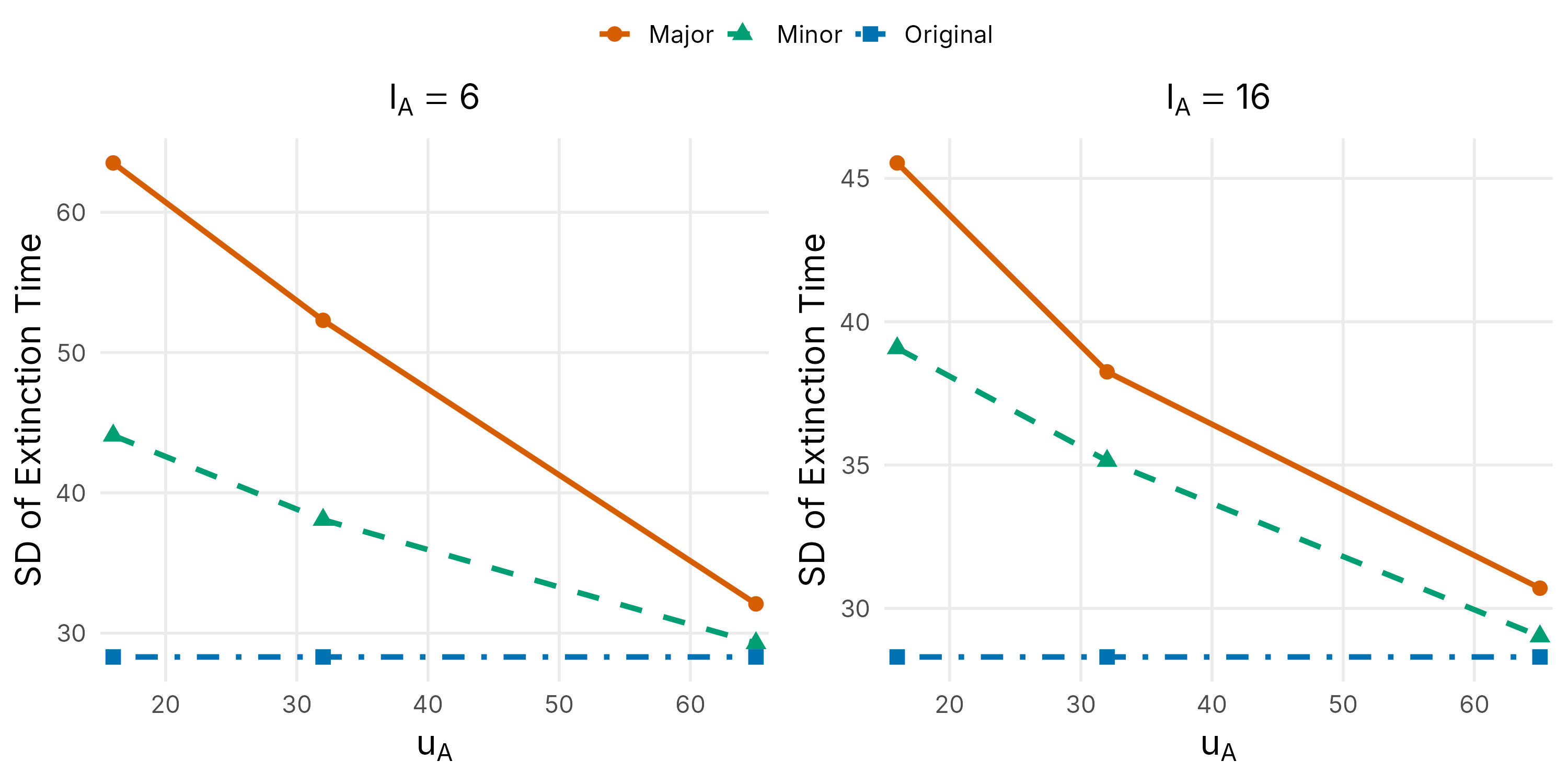}
  \caption{Standard deviation of extinction time considering six combinations of control policy thresholds and three scenarios of transmission (major, minor, original)}
  \label{fig:2}
\end{figure}

In Figure \ref{fig:1}, the expected values of the extinction time for the considered combinations are given, accompanied by the respective standard deviations (Figure \ref{fig:2}). A key pattern in the measles application is that stronger measures and earlier activations tend to prolong the epidemic. In particular, moving from the baseline to more stringent control systematically increases the expected extinction time and often its dispersion, indicating longer outbreaks sustained at suppressed transmission levels. 

The same pattern emerges as $u_A$ decreases, which corresponds to earlier activation of control policies. From an operational perspective, this suggests that policies implemented early may successfully keep incidence low, but they do so at the expense of prolonging the time to eradication, which may be undesirable when epidemic duration constitutes an additional cost.

\vspace{-6pt}

\begin{figure}[H]
  \centering
 \begin{subfigure}{0.4\linewidth}
    \centering
    \includegraphics[width=\linewidth]{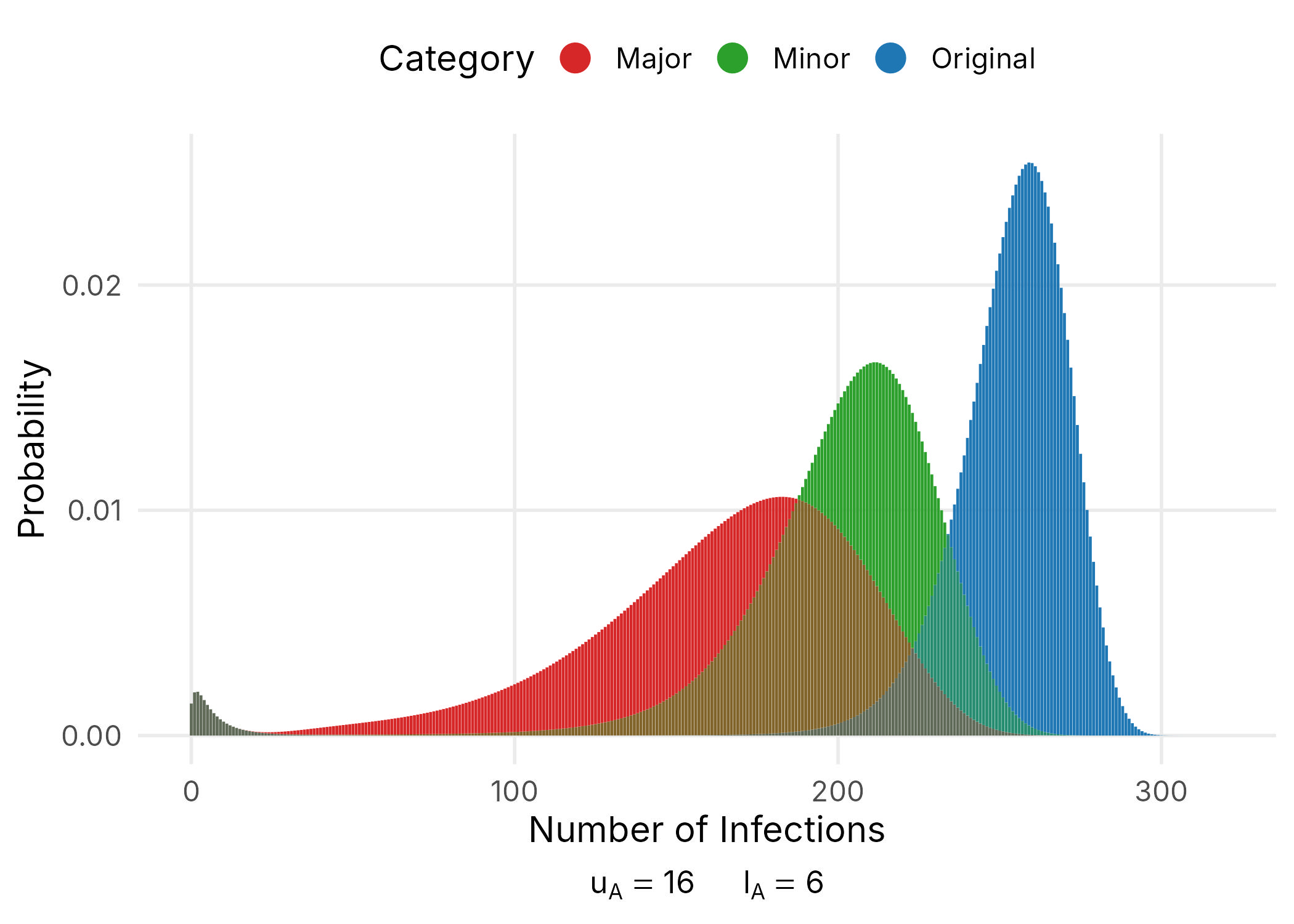}
    \label{fig:six-a}
  \end{subfigure}\hfill
  \begin{subfigure}{0.4\linewidth}
    \centering
    \includegraphics[width=\linewidth]{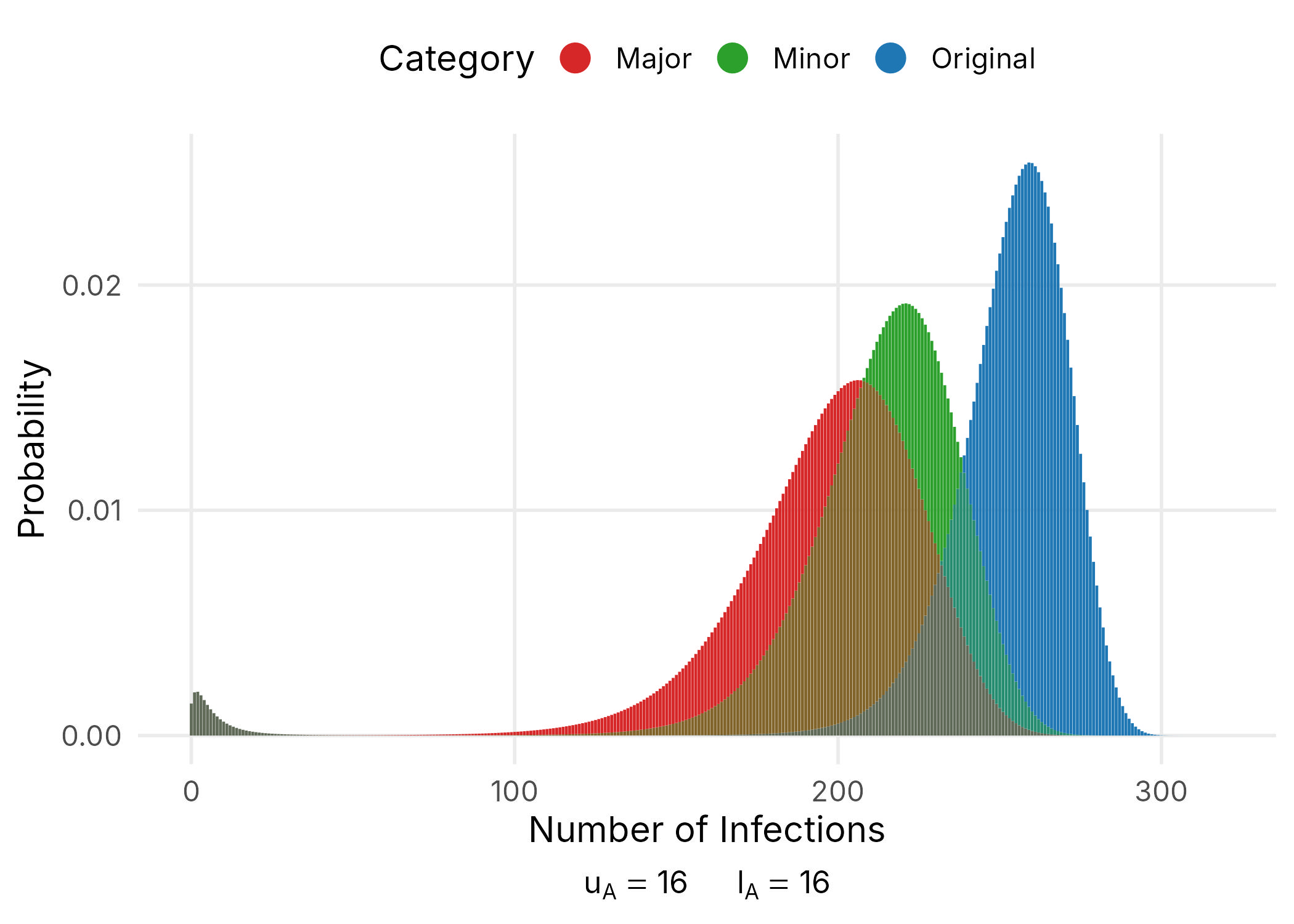}
    \label{fig:six-b}
  \end{subfigure}

  \begin{subfigure}{0.4\linewidth}
    \centering
    \includegraphics[width=\linewidth]{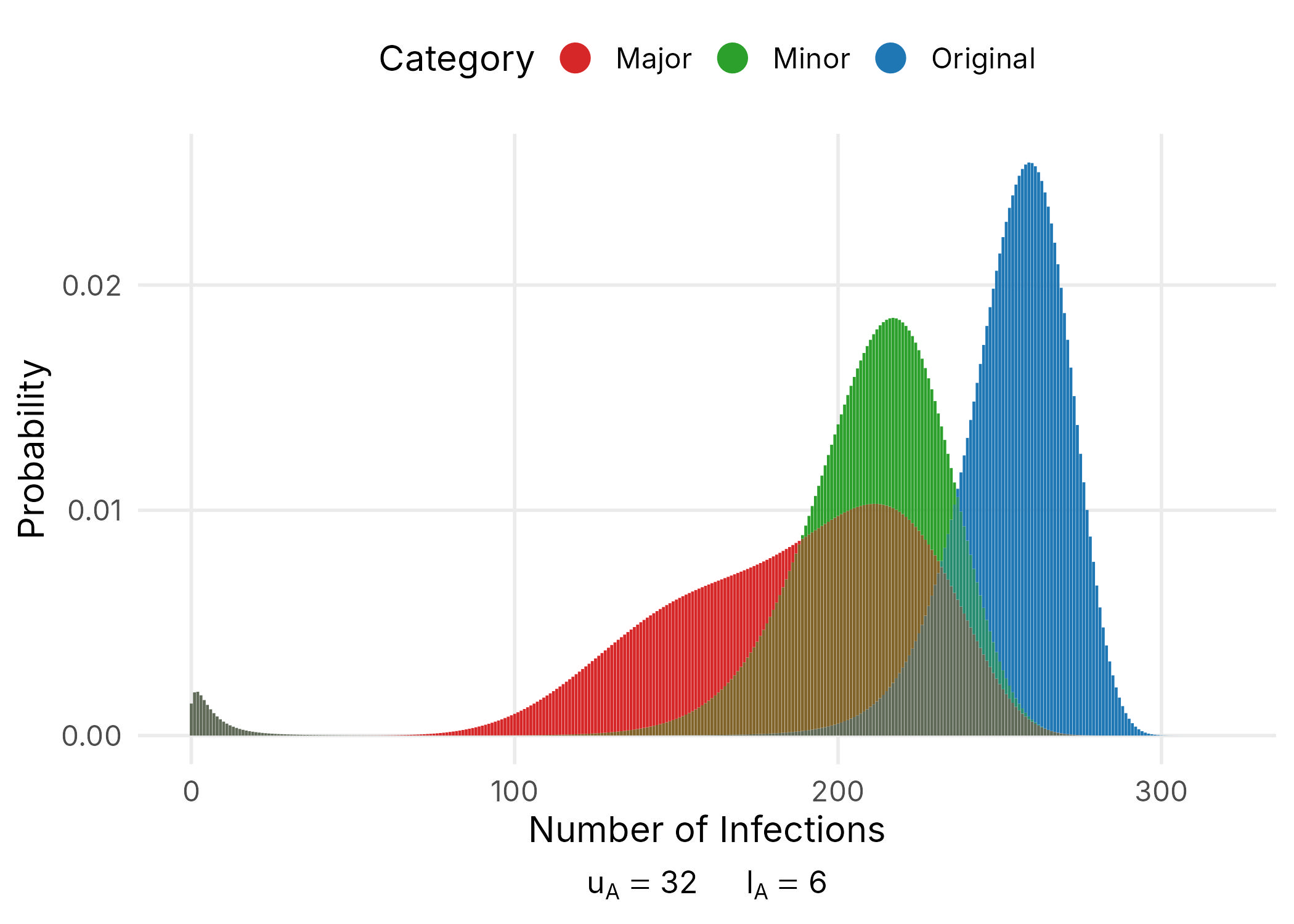}
    \label{fig:six-c}
  \end{subfigure}\hfill
  \begin{subfigure}{0.4\linewidth}
    \centering
    \includegraphics[width=\linewidth]{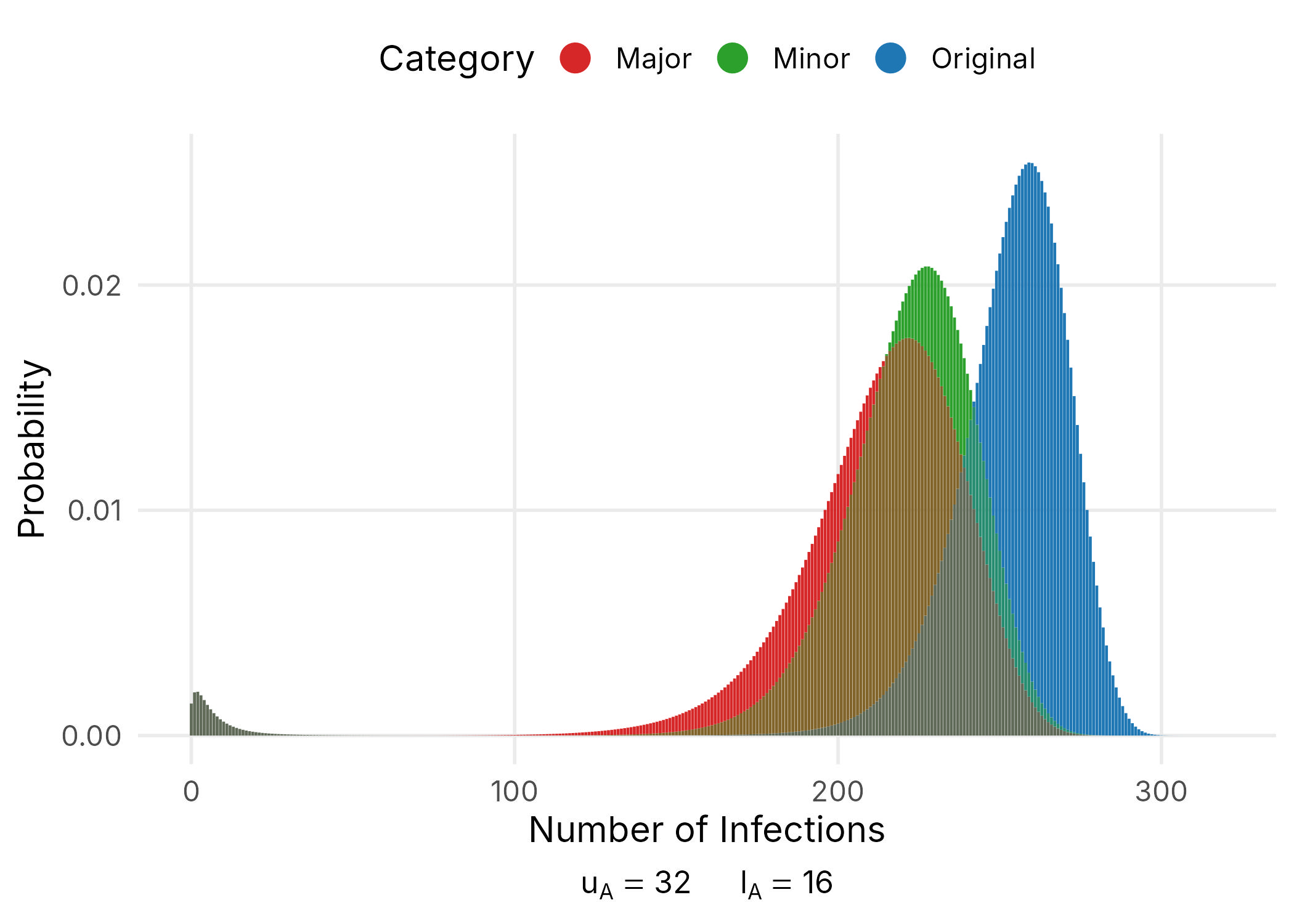}
    \label{fig:six-d}
  \end{subfigure}
  \begin{subfigure}{0.4\linewidth}
    \centering
    \includegraphics[width=\linewidth]{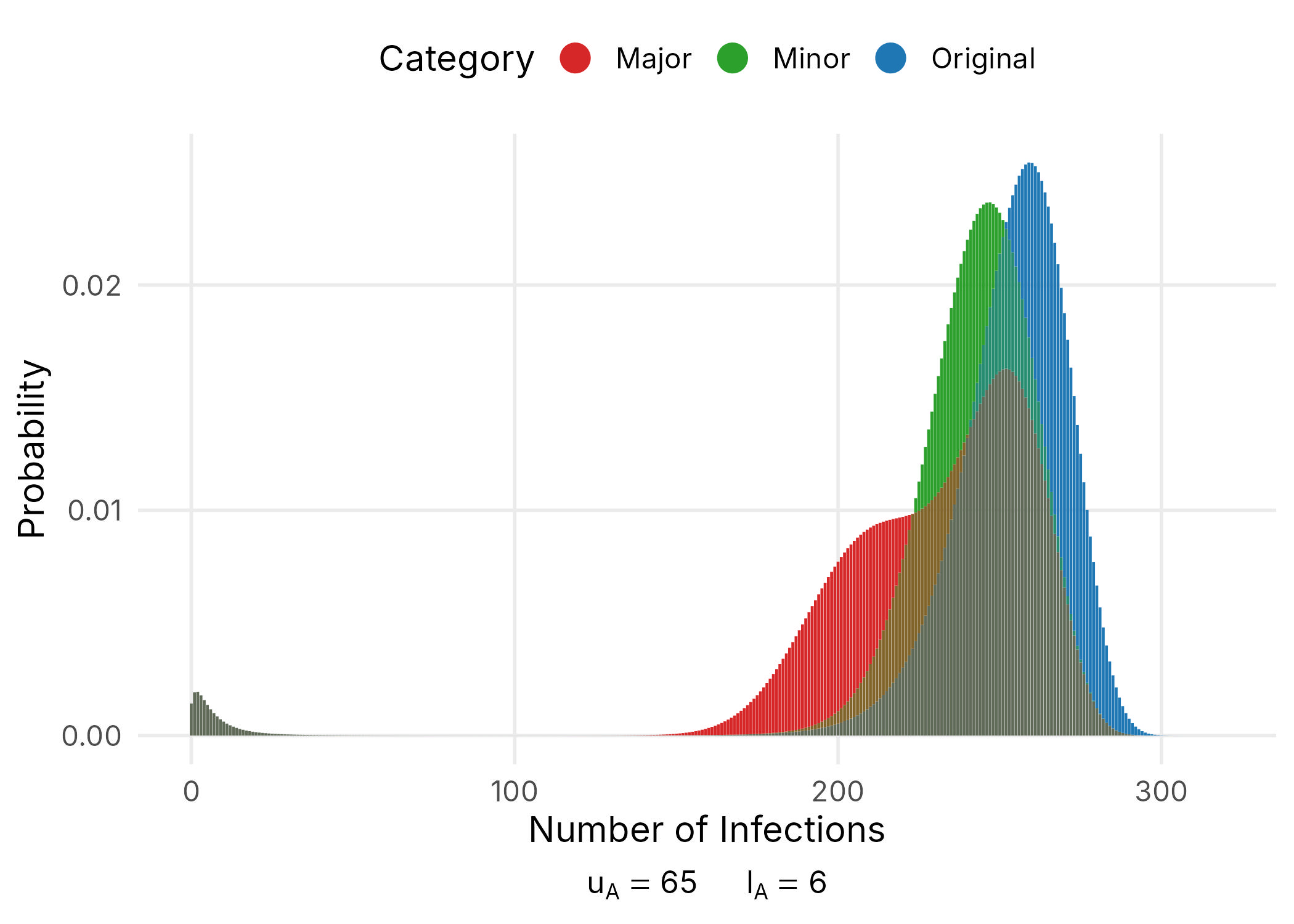}
    \label{fig:six-e}
  \end{subfigure}\hfill
  \begin{subfigure}{0.4\linewidth}
    \centering
    \includegraphics[width=\linewidth]{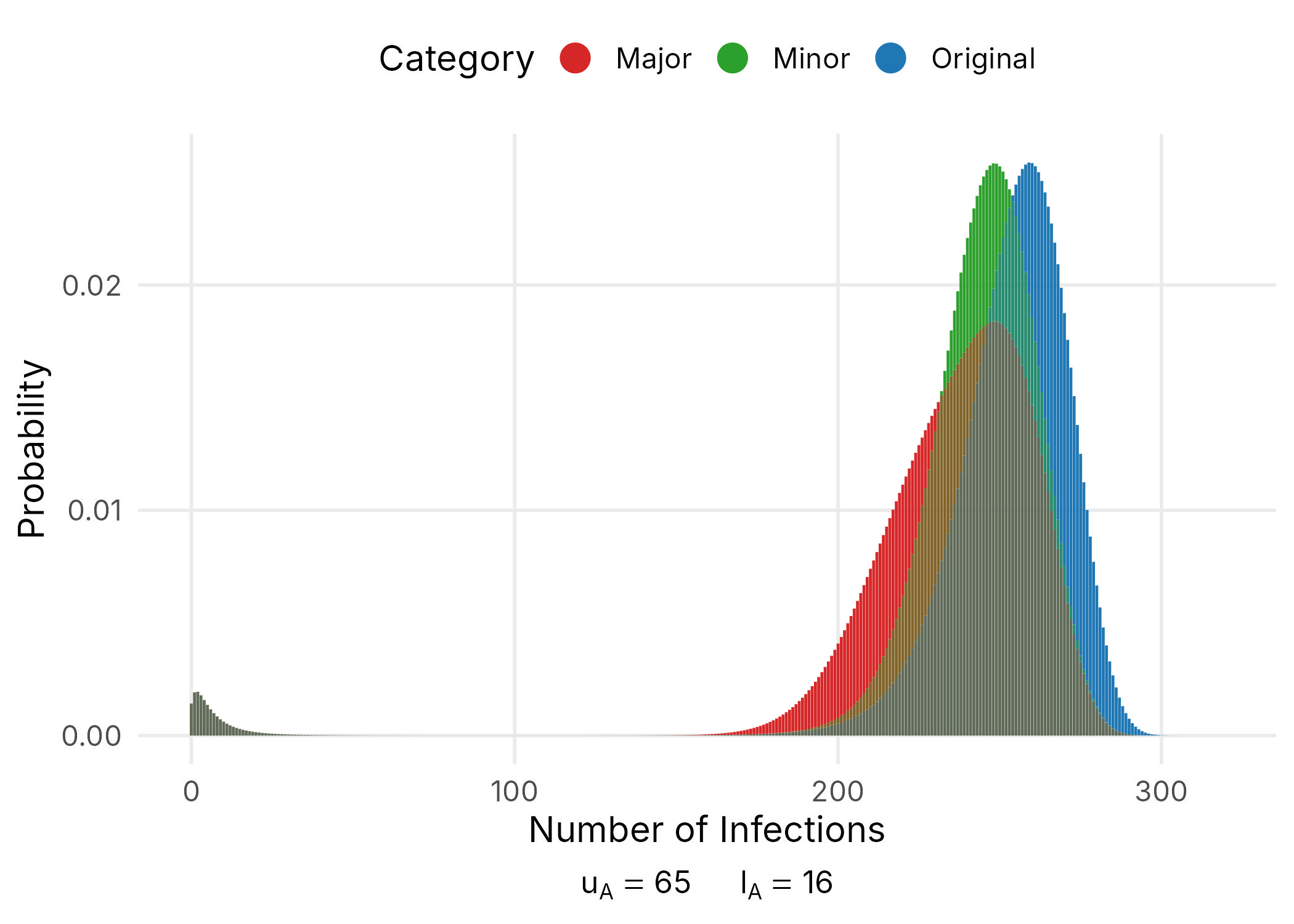}
    \label{fig:six-f}
  \end{subfigure}
  \caption{Probability mass functions for the total number of infections. The six panels represent different combinations of the de-activation $l_A$ and activation $u_A$ control policy thresholds}
  \label{fig:six}
\end{figure}

According to Figure \ref{fig:six}, the distributions are bimodal, with a small first peak at low counts. This peak corresponds to outbreaks that end after a few infections. Beyond this, the probability mass functions shift leftward as policies become more stringent or are triggered earlier, concentrating mass on smaller outbreak sizes (Figure \ref{fig:six}). Relative to the baseline, minor control produces a noticeable left shift, while major control shifts the distribution further and makes it wider than under minor control. Across the six panels, timing and stringency act complementarily. Early activation with sustained control outperforms late or brief control even at the same intensity, indicating that trigger placement can be as consequential as the magnitude of transmission reduction.

\begin{figure}[H]
  \centering
  \includegraphics[width=0.7\linewidth]{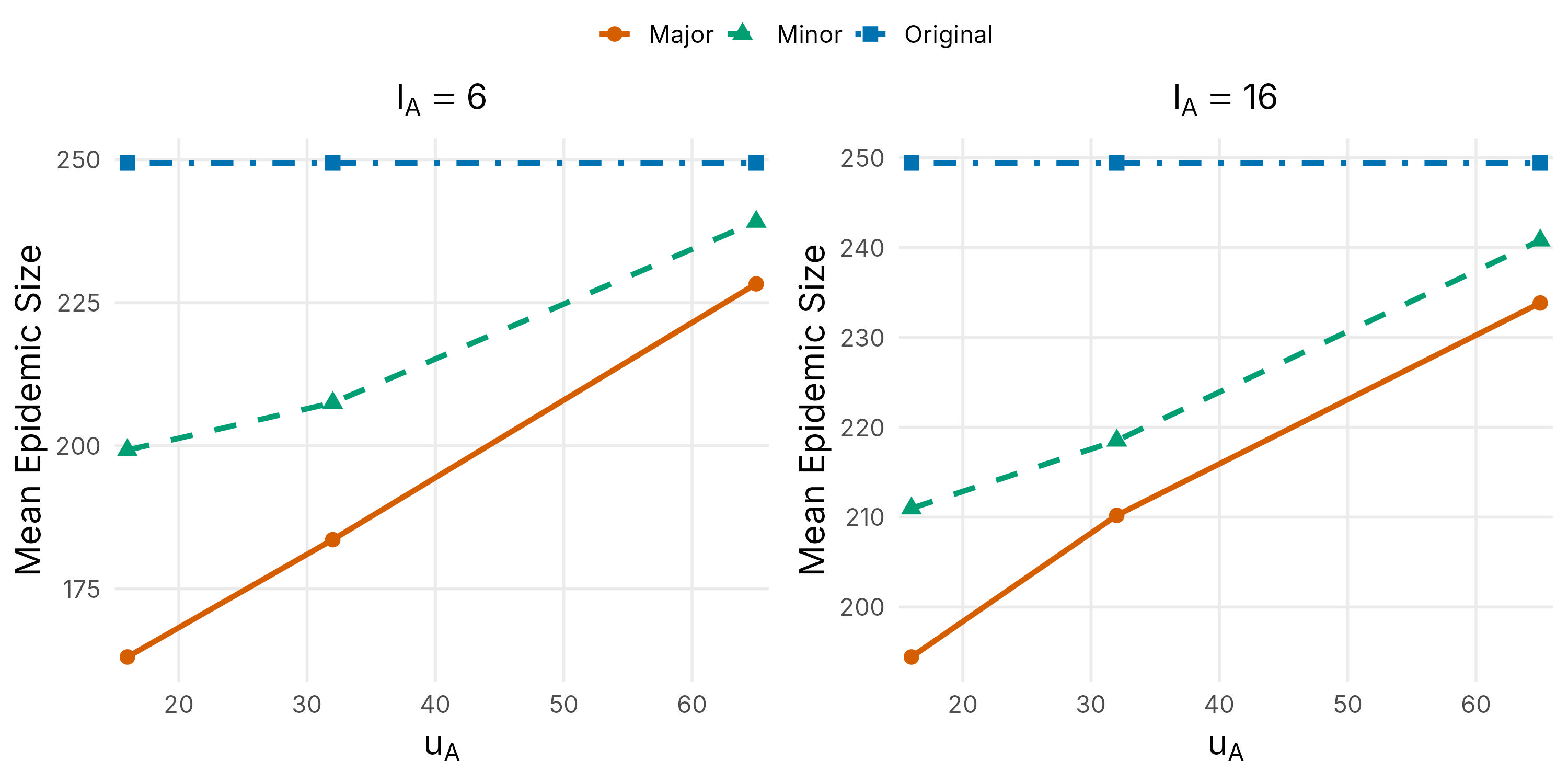}
  \caption{Expected number of infections until disease extinction considering six combinations of control policy thresholds and three scenarios of transmission (major, minor, original)}
  \label{fig:4}
\end{figure}

\begin{figure}[H]
  \centering
  \includegraphics[width=0.7\linewidth]{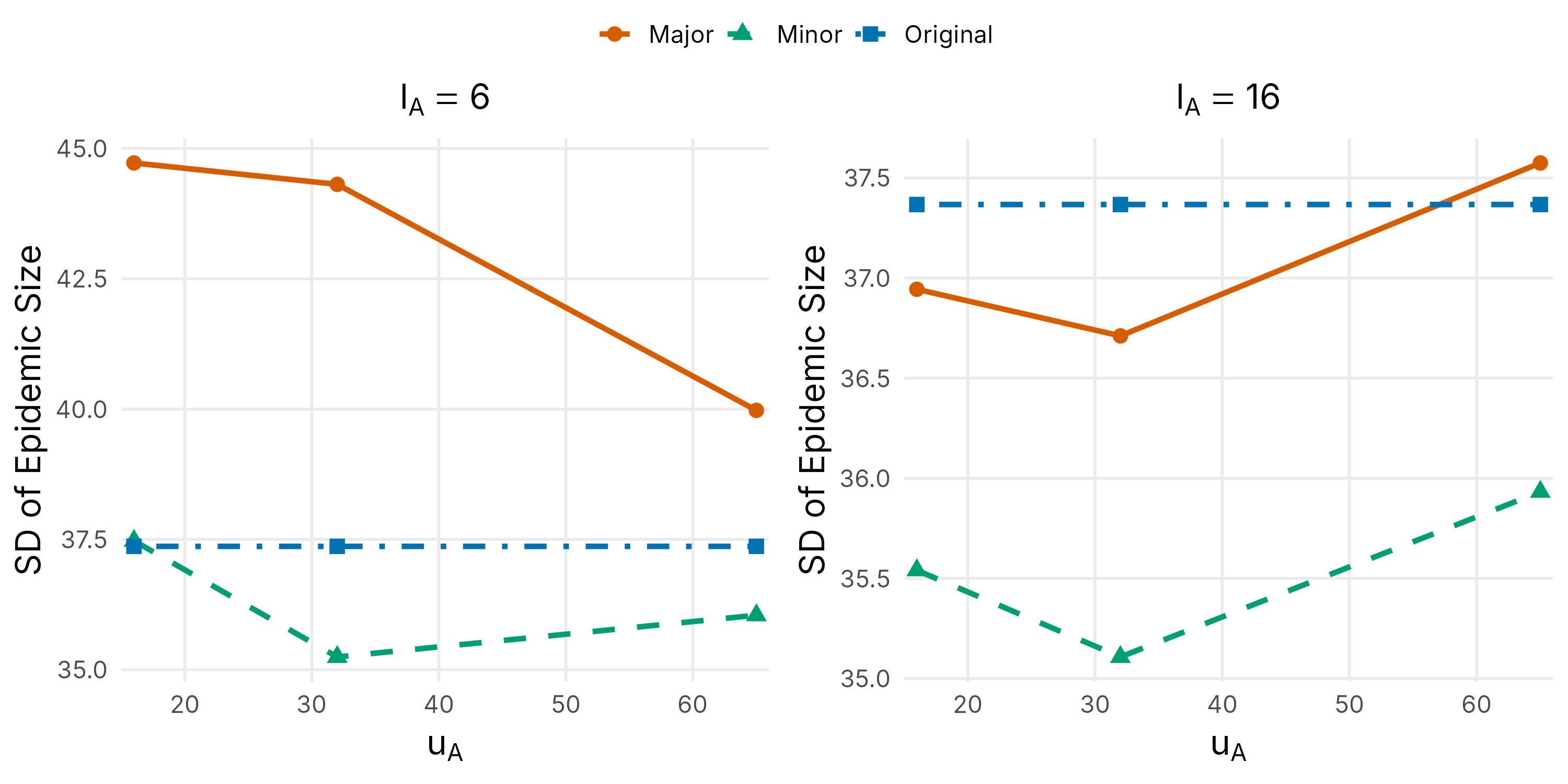}
  \caption{Standard deviation of total infections considering six combinations of control policy thresholds and three scenarios of transmission (major, minor, original)}
  \label{fig:5}
\end{figure}

The expected total number of infections declines monotonically with stronger and earlier control, with the steepest drops obtained when moving from the baseline to major control at low $u_A$ and low $l_A$ thresholds (Figure \ref{fig:4}). The standard deviation varies much less across the policies (Figure \ref{fig:5}). It is largest under major control with $l_A=6$, for which the distribution of the total number of infections is wider. In contrast, late activation (e.g., $u_A \approx 0.2N$) leaves the distribution close to the baseline, which reflects larger outbreaks.

\vspace{-6pt}

Taken together, Figures \ref{fig:1}--\ref{fig:5} quantify a balance between how long the outbreak lasts and how large it becomes. If decision-makers weigh prolonged interventions and their socioeconomic burden heavily, then early activation may be counterproductive despite reducing cases. Conversely, later triggers tend to shorten duration but at the cost of more infections. Therefore, $u_A$ and $l_A$ should be selected to balance these objectives explicitly, recognizing that earlier and stricter control can lengthen the path to extinction even as it reduces the outbreak size.

\section{Discussion and conclusions}
In this paper, we formulate a threshold-triggered stochastic SIR model as a CTMC, in which control measures are activated when the number of infectious individuals exceeds an upper threshold $u_A$ and are de-activated when it falls to a lower threshold $l_A$. The state space is thus augmented with a binary intervention mode. The introduced approach yields a sparse, block-structured generator matrix, amenable to analysis. Building on this structure, we derive numerically stable, computationally efficient, element-wise formulas for key stochastic descriptors, reducing storage requirements and improving scalability relative to matrix-oriented formulations. Through an empirical application to the 2024–2025 measles outbreak in Ireland, we show how threshold placement reconfigures the trade-off between epidemic duration and size.

The unidirectional structure of the SIR model provides a significant advantage to the introduced modeling approach. Since the number of susceptible individuals is nonincreasing as we move to future phases of the epidemic, the generator matrix and its submatrices exhibit triangular forms, which we exploit to derive computationally efficient element-wise expressions. On the other hand, in the case of a model with a cyclical structure (e.g., SIS, SIRS, SIVS), the triangular forms would be replaced by block-tridiagonal ones, for which matrix-oriented formulas are commonly used \citep{Amador2014,Amador2016,Papageorgiou2023a,Papageorgiou2025e}. In this case, sparse matrix representations are advisable to store high-dimensional matrices and reduce the computational burden, as suggested in \citet{Papageorgiou2024d} and \citet{Papageorgiou2025b}.

The results of Section \ref{Results} indicate that the timing, duration, and stringency of interventions exert decisive and interacting effects on epidemic trajectories.  Overall, the findings highlight a fundamental trade-off between outbreak size and duration, implying that policies optimized with respect to one criterion may perform poorly with respect to the other. Accordingly, control policies should be designed on the basis of both random variables so as to achieve the most appropriate balance between epidemic duration and intensity.

Finally, there are some interesting extensions that could enrich the present framework and represent possible pathways for future research. First, introducing explicit delays in activation and de-activation via reporting lags or stochastic decision times would better reflect operational frictions and allow assessment of their impact on extinction time and outbreak size. Second, relaxing the constant-population assumption to allow births, deaths, and migration would enable analysis of open systems where importation and demographic turnover sustain transmission. Lastly, incorporating capacity-limited compartments as constrained subsystems would capture saturation effects and their feedback on transmission and outcomes. 

\section*{Data availability}
The data analyzed in Section~\ref{Results} are publicly available from the Health Protection Surveillance Centre at \url{https://notifiabledisease.hpsc.ie/}.

\section*{Declaration of competing interests}
The authors declare that they have no known competing financial interests or personal relationships that could have appeared to influence the work reported in this paper.

\section*{Acknowledgements}
This research was partially supported by MICIU/AEI/10.13039/501100011033/ FEDER, UE (Project PID2024-158823NB-I00).

\section*{Appendix A}
In this Appendix, we provide the element-wise representation of the submatrices introduced in Section 2.2, together with their dimensions, where ${d^{(0)}_{s}}=\min\{N-s,u_A\}$ and ${d^{(1)}_{s}}=N-s-l_A$. The three blocks of each submatrix $\mathbf{Q}_{s,s}$, namely $\mathbf{A}_s^{0,0}$, of dimension ${d^{(0)}_{s}}\times{d^{(0)}_{s}}$, for $s\in\{0,\ldots,N-1\}$, and $\mathbf{A}_s^{1,1}$ and $\mathbf{A}_s^{1,0}$, of dimensions ${d^{(1)}_{s}}\times{d^{(1)}_{s}}$ and ${d^{(1)}_{s}}\times{d^{(0)}_{s}}$, respectively, for $s\in\{0,\ldots,N-l_A-1\}$, can be represented element-wise as

\begin{equation*}
(\mathbf{A}_{s}^{0,0})_{i,j} =
\begin{cases}
-(\gamma + \beta^{(0)} s)i, & \text{if } i\in\{1,\ldots,{d^{(0)}_{s}}\} \text{ and } j=i, \\[6pt]
\gamma i, & \text{if } i\in\{2,\ldots,{d^{(0)}_{s}}\} \text{ and } j=i-1, \\[6pt]
0, & \text{otherwise},
\end{cases}
\end{equation*}

\begin{equation*}
(\mathbf{A}_{s}^{1,1})_{i,j} =
\begin{cases}
-(\gamma + \beta^{(1)} s)(l_A+i), & \text{if } i\in\{1,\ldots,{d^{(1)}_{s}}\} \text{ and } j=i, \\[6pt]
\gamma (l_A+i), & \text{if } i\in\{2,\ldots,{d^{(1)}_{s}}\} \text{ and } j=i-1, \\[6pt]
0, & \text{otherwise},
\end{cases}
\end{equation*}

\begin{equation*}
(\mathbf{A}_{s}^{1,0})_{i,j} =
\begin{cases}
\gamma (l_A+1), & \text{if } i=1 \text{ and } j=l_A, \\[6pt]
0, & \text{otherwise}.
\end{cases}
\end{equation*}
Moreover, the blocks of each $\mathbf{Q}_{s,s-1}$ submatrix, namely $\mathbf{B}_s^{0,0}$, of dimension ${d^{(0)}_{s}}\times{d^{(0)}_{s-1}}$, for $s\in\{1,\ldots,N-1\}$, $\mathbf{B}_s^{0,1}$, of dimension ${d^{(0)}_{s}}\times{d^{(1)}_{s-1}}$, for $s\in\{1,\ldots,N-l_A\}$, and $\mathbf{B}_s^{1,1}$, of dimension ${d^{(1)}_{s}}\times{d^{(1)}_{s-1}}$, for $s\in\{1,\ldots,N-l_A-1\}$, can be described as

\begin{equation*}
(\mathbf{B}_{s}^{0,0})_{i,j} =
\begin{cases}
\beta^{(0)} s\, i, & \text{if } i\in\{1,\ldots,\min\{u_A-1,N-s\}\} \text{ and } j=i+1, \\[6pt]
0, & \text{otherwise},
\end{cases}
\end{equation*}

\begin{equation*}
(\mathbf{B}_{s}^{1,1})_{i,j} =
\begin{cases}
\beta^{(1)} s \,(l_A+i), & \text{if } i\in\{1,\ldots,{d^{(1)}_{s}}\} \text{ and } j=i+1, \\[6pt]
0, & \text{otherwise},
\end{cases}
\end{equation*}

\begin{equation*}
(\mathbf{B}_{s}^{0,1})_{i,j} =
\begin{cases}
\beta^{(0)} s\, u_A, & \text{if } s\le N-u_A,\ i=u_A \text{ and } j=u_A-l_A+1, \\[6pt]
0, & \text{otherwise}.
\end{cases}
\end{equation*}
Finally, the structure of the $\mathbf{C}_s^0$ matrix, of dimension ${d^{(0)}_{s}}\times N$, for $s\in\{0,\ldots,N-1\}$, can be equivalently presented as
\begin{equation*}
(\mathbf{C}_{s}^{0})_{i,j} =
\begin{cases}
\gamma, & \text{if } i = 1 \text{ and } j = s+1, \\[6pt]
0, & \text{otherwise}.
\end{cases}
\end{equation*}

\section*{Appendix B}
In this appendix, we provide more details for the part of the  proof regarding the expressions for the LSTs of the extinction time, in the case in which the number of susceptible individuals is non-zero. We consider $s\in\{1,\ldots,N-l_A-1\}$, where both sublevels exist. For $s\in\{N-l_A,\ldots,N-1\}$, we have $\mathbf{Q}_{s,s}=\mathbf{A}^{0,0}_s$ and only the part concerning $L_s^{(0)}$ is needed. For the remainder of the proof, we exploit the block-triangular structure of the related submatrices and employ properties of matrix inversion together with the Sherman--Morrison formula, as presented in Remark \ref{remark2.1}. Specifically, according to formula \eqref{14}, we derive the matrix expression
\begin{equation}\label{27}
\mathbf{y}_s(z)=(z\mathbf{I}-\mathbf{Q}_{s,s} )^{-1}\mathbf{Q}_{s,s-1}\,\mathbf{y}_{s-1} (z)+(z\mathbf{I}-\mathbf{Q}_{s,s} )^{-1} \mathbf{Q}_{s,a} \mathbf{1}_{|{L}_a|}.   
\end{equation}
To facilitate the derivation of an explicit computational scheme, we will explore the two parts of the right side of \eqref{27} separately.

For the part $(z \mathbf{I}-\mathbf{Q}_{s,s} )^{-1}\mathbf{Q}_{s,a}\mathbf{1}_{|{L}_a|}$ of formula \eqref{27}, according to the process used in the proof of Theorem~\ref{th1} for the calculation of $\mathbf{y}_0(z)$, we have
\begin{equation} 
(z\mathbf{I}-\mathbf{A}_s^{0,0})^{-1}\mathbf{C}_s^{0}\mathbf{1}_{|{L}_a|}
=
\begin{pmatrix} \label{28}
\dfrac{\gamma}{z+q_{s,1,0}}\\[6pt]
\vdots\\[2pt]
\dfrac{\gamma^{{d^{(0)}_{s}}}\, {d^{(0)}_{s}}!}{\displaystyle\prod_{j=1}^{{d^{(0)}_{s}}}(z+q_{s,j,0})}
\end{pmatrix},
\end{equation}
and
\begin{equation}   
(z\mathbf{I}-\mathbf{A}_s^{1,1})^{-1} \, \mathbf{A}_s^{1,0} \, (z\mathbf{I}-\mathbf{A}_s^{0,0})^{-1} \mathbf{C}_s^{0}\mathbf{1}_{|{L}_a|} 
=
\frac{\gamma^{\,l_A}\, l_A !}{\displaystyle\prod_{j=1}^{l_A}(z+q_{s,j,0})}
\begin{pmatrix}
\dfrac{\gamma(l_A+1)}{z+q_{s,l_A+1,1}}\\[6pt]
\vdots\\[2pt]
\dfrac{\gamma^{{d^{(1)}_{s}}}\displaystyle\prod_{j=1}^{{d^{(1)}_{s}}}(l_A+j)}{\displaystyle\prod_{j=1}^{{d^{(1)}_{s}}}(z+q_{s,l_A+j,1})}
\end{pmatrix},
\end{equation}
for levels ${L}_s^{(0)}$ and ${L}_s^{(1)}$, respectively. 

Now, for the part $(z\mathbf{I}-\mathbf{Q}_{s,s})^{-1} \mathbf{Q}_{s,s-1} \mathbf{y}_{s-1}(z)$ of \eqref{27}, we obtain
{\small
\begin{equation} \label{30}
\begin{aligned}
&(z\mathbf{I}-\mathbf{Q}_{s,s})^{-1}\,\mathbf{Q}_{s,s-1}\,\mathbf{y}_{s-1}(z) \\
&=
\Biggl(
\begin{pmatrix}
z\mathbf{I}-\mathbf{A}_s^{0,0} & \mathbf{0}\\
\mathbf{0} & z\mathbf{I}-\mathbf{A}_s^{1,1}
\end{pmatrix}
+
\begin{pmatrix}
\mathbf{0} & \mathbf{0}\\
-\mathbf{A}_s^{1,0} & \mathbf{0}
\end{pmatrix}
\Biggr)^{-1}
\begin{pmatrix}
\mathbf{B}_s^{0,0} & \mathbf{B}_s^{0,1}\\
\mathbf{0} & \mathbf{B}_s^{1,1}
\end{pmatrix}
\mathbf{y}_{s-1}(z)
\\
&=
\Biggl(
\begin{pmatrix}
z\mathbf{I} - \mathbf{A}_{s}^{0,0} & \mathbf{0} \\
\mathbf{0} & z\mathbf{I} - \mathbf{A}_{s}^{1,1}
\end{pmatrix} 
-\gamma(l_A+1)\, \mathbf{e}_{{d^{(0)}_{s}}+1}({d^{(1)}_{s}}+{d^{(0)}_{s}})\, \mathbf{e}_{l_A}^{\top}({d^{(1)}_{s}}+{d^{(0)}_{s}})
\Biggr)^{-1}
\begin{pmatrix}
\mathbf{B}_s^{0,0} & \mathbf{B}_s^{0,1}\\
\mathbf{0} & \mathbf{B}_s^{1,1}
\end{pmatrix}
\mathbf{y}_{s-1}(z).
\end{aligned}
\end{equation}
\noindent Applying the Sherman--Morrison formula (\ref{5}) yields
\begin{equation}
\begin{aligned}
&(z\mathbf{I}-\mathbf{Q}_{s,s})^{-1}\,\mathbf{Q}_{s,s-1}\,\mathbf{y}_{s-1}(z) \\
&=
\Biggl[
\begin{pmatrix}
(z\mathbf{I} - \mathbf{A}_{s}^{0,0})^{-1} & \mathbf{0} \\
\mathbf{0} & (z\mathbf{I} - \mathbf{A}_{s}^{1,1})^{-1}
\end{pmatrix} \\
&+\frac{\gamma(l_A+1)}{1-\gamma(l_A+1)\,
\mathbf{e}_{l_A}^{\top}({d^{(1)}_{s}}+{d^{(0)}_{s}})
\begin{pmatrix}
(z\mathbf{I} - \mathbf{A}_{s}^{0,0})^{-1} & \mathbf{0} \\
\mathbf{0} & (z\mathbf{I} - \mathbf{A}_{s}^{1,1})^{-1}
\end{pmatrix}
\mathbf{e}_{{d^{(0)}_{s}}+1}({d^{(1)}_{s}}+{d^{(0)}_{s}})}
\\
&\cdot
\begin{pmatrix}
(z\mathbf{I} - \mathbf{A}_{s}^{0,0})^{-1} & \mathbf{0} \\
\mathbf{0} & (z\mathbf{I} - \mathbf{A}_{s}^{1,1})^{-1}
\end{pmatrix} 
\mathbf{e}_{{d^{(0)}_{s}}+1}({d^{(1)}_{s}}+{d^{(0)}_{s}})\,
\mathbf{e}_{l_A}^{\top}({d^{(1)}_{s}}+{d^{(0)}_{s}})
\begin{pmatrix}
(z\mathbf{I} - \mathbf{A}_{s}^{0,0})^{-1} & \mathbf{0} \\
\mathbf{0} & (z\mathbf{I} - \mathbf{A}_{s}^{1,1})^{-1}
\end{pmatrix} 
\Biggr]
\\
&\cdot
\begin{pmatrix}
\mathbf{B}_s^{0,0} & \mathbf{B}_s^{0,1}\\
\mathbf{0} & \mathbf{B}_s^{1,1}
\end{pmatrix}
\, \mathbf{y}_{s-1}(z).
\end{aligned}
\end{equation}
}
In addition, \[\mathbf{e}_{l_A}^{\top} ({d^{(1)}_{s}}+{d^{(0)}_{s}})
\begin{pmatrix}
(z\mathbf{I} - \mathbf{A}_{s}^{0,0})^{-1} & \mathbf{0} \\
\mathbf{0} & (z\mathbf{I} - \mathbf{A}_{s}^{1,1})^{-1}
\end{pmatrix}
\mathbf{e}_{{d^{(0)}_{s}}+1} ({d^{(1)}_{s}}+{d^{(0)}_{s}})\]
is the element in the \(l_A\)-th row and $({d^{(0)}_{s}}+1)$-th column, which is equal to 0. Also, 
\[\begin{pmatrix}
(z\mathbf{I} - \mathbf{A}_{s}^{0,0})^{-1} & \mathbf{0} \\
\mathbf{0} & (z\mathbf{I} - \mathbf{A}_{s}^{1,1})^{-1}
\end{pmatrix}  \mathbf{e}_{{d^{(0)}_{s}}+1}({d^{(1)}_{s}}+{d^{(0)}_{s}})\]
is the $({d^{(0)}_{s}}+1)$-th column of the matrix, and 
\[\mathbf{e}_{l_A}^{\top}({d^{(1)}_{s}}+{d^{(0)}_{s}}) 
\begin{pmatrix}
(z\mathbf{I} - \mathbf{A}_{s}^{0,0})^{-1} & \mathbf{0} \\
\mathbf{0} & (z\mathbf{I} - \mathbf{A}_{s}^{1,1})^{-1}
\end{pmatrix} \]
corresponds to the $l_A$-th row. As a result,
{\small
\begin{equation}
\begin{aligned}
&\Biggl[
\begin{pmatrix}
(z\mathbf{I} - \mathbf{A}_{s}^{0,0})^{-1} & \mathbf{0} \\
\mathbf{0} & (z\mathbf{I} - \mathbf{A}_{s}^{1,1})^{-1}
\end{pmatrix} 
\\
&\quad +\,\gamma(l_A+1)\,
\begin{pmatrix}
\mathbf{0}_{{d^{(0)}_{s}}\times 1}\\
(z\mathbf{I}-\mathbf{A}_s^{1,1})^{-1}\mathbf{e}_1({d^{(1)}_{s}})
\end{pmatrix}
\begin{pmatrix}
\mathbf{e}_{l_A}^{\top}({d^{(0)}_{s}})\,(z\mathbf{I}-\mathbf{A}_s^{0,0})^{-1} & \mathbf{0}_{1\times {d^{(1)}_{s}}}
\end{pmatrix}
\Biggr]
\begin{pmatrix}
\mathbf{B}_s^{0,0} & \mathbf{B}_s^{0,1}\\
\mathbf{0} & \mathbf{B}_s^{1,1}
\end{pmatrix}
\mathbf{y}_{s-1}(z)
\\[6pt]
&=
\begin{pmatrix}
(z\mathbf{I}-\mathbf{A}_s^{0,0})^{-1} & \mathbf{0}\\
\mathbf{F} & (z\mathbf{I}-\mathbf{A}_s^{1,1})^{-1}
\end{pmatrix}
\begin{pmatrix}
\mathbf{B}_s^{0,0} & \mathbf{B}_s^{0,1}\\
\mathbf{0} & \mathbf{B}_s^{1,1}
\end{pmatrix}
\mathbf{y}_{s-1}(z)
\\[6pt]
&=
\begin{pmatrix}
(z\mathbf{I}-\mathbf{A}_s^{0,0})^{-1}\mathbf{B}_s^{0,0} &
(z\mathbf{I}-\mathbf{A}_s^{0,0})^{-1}\mathbf{B}_s^{0,1}\\
\mathbf{F}\mathbf{B}_s^{0,0} &
\mathbf{F}\mathbf{B}_s^{0,1}+(z\mathbf{I}-\mathbf{A}_s^{1,1})^{-1}\mathbf{B}_s^{1,1}
\end{pmatrix}
\mathbf{y}_{s-1}(z),
\end{aligned}
\end{equation}
}
 where the rows of $\mathbf{F}$ are indexed by $i\in\{l_A+1,\ldots,N-s\}$ and its entries are $D_{ij}/j$ for $j\in\{1,\ldots,l_A\}$ and $0$ otherwise, with $D_{ij}$ given in Theorem~\ref{th1}.

For the part corresponding to ${L}_s^{(0)}$, we obtain 
{\scriptsize
\begin{align}
& (z\mathbf{I}-\mathbf{A}_s^{0,0})^{-1}\mathbf{B}_s^{0,0}\,\mathbf{y}_{s-1}^{(0)}(z) +
(z\mathbf{I}- \mathbf{A}_s^{0,0})^{-1}\mathbf{B}_s^{0,1}\,\mathbf{y}_{s-1}^{(1)}(z) \nonumber
\\ 
&=
\begin{pmatrix}
0 & \dfrac{\beta^{(0)}s}{\,z+q_{s,1,0}\,} & \cdots & 0\\[8pt]
0 & \dfrac{\beta^{(0)}s\,\gamma\,2!}{\displaystyle\prod_{j=1}^{2}\!\bigl(z+q_{s,j,0}\bigr)} & \ddots & \vdots\\
\vdots & \vdots & \ddots & \vdots\\[6pt]
0 & \dfrac{\beta^{(0)}s\,\gamma^{{d^{(0)}_{s}}-1}\,{d^{(0)}_{s}}!}{\displaystyle\prod_{j=1}^{{d^{(0)}_{s}}}\!\bigl(z+q_{s,j,0}\bigr)} & \cdots & \dfrac{\beta^{(0)}s\,{d^{(0)}_{s}}}{\,z+q_{s,{d^{(0)}_{s}},0}\,}
\end{pmatrix}
\mathbf{y}_{s-1}^{(0)}(z)
+ \dfrac{\beta^{(0)}s\,u_A}{\,z+q_{s,u_A,0}\,}
\mathbf{e}_{u_A}({d^{(0)}_{s}})\,
\mathbf{e}_{\,u_A+1-l_A}^{\top}({d^{(1)}_{s}}+1)\,
\mathbf{y}_{s-1}^{(1)}(z). \label{33}
\end{align}
}
\noindent The last column of the matrix in \eqref{33} is present only for $s\in\{N-u_A+1,\ldots,N-1\}$, where ${d^{(0)}_{s-1}}={d^{(0)}_{s}}+1$. For $s\in\{1,\ldots,N-u_A\}$, the corresponding term is the second term of \eqref{33}, which is omitted for $s>N-u_A$ because $\mathbf{B}_s^{0,1}$ is zero in that case. Now, considering formula \eqref{28}, the elements of the $\mathbf{y}_s^{(0)}(z)$ vector are given by Equation \eqref{eq10}.

For the part corresponding to ${L}_s^{(1)}$, we obtain
\begin{equation*}   
\mathbf{F}\,\mathbf{B}_s^{0,0}\,\mathbf{y}_{s-1}^{(0)}(z)
\;+\;
\Bigl(\mathbf{F}\,\mathbf{B}_s^{0,1} + (z\mathbf{I}-\mathbf{A}_s^{1,1})^{-1}\,\mathbf{B}_s^{1,1}\Bigr)\,\mathbf{y}_{s-1}^{(1)}(z).
\end{equation*}
A similar argument to that of \eqref{30}--\eqref{33} yields the element-wise formula \eqref{eq11}.

\bibliographystyle{apalike}
\bibliography{references}

\end{document}